\documentclass[aps,pra,twocolumn,superscriptaddress,nofootinbib,longbibliography]{revtex4-2}

\usepackage{amsmath,amssymb,amsfonts}
\usepackage{graphicx}
\usepackage{textcomp}
\usepackage{xcolor}
\usepackage[colorlinks=true,linkcolor=blue,citecolor=blue,urlcolor=blue]{hyperref}
\usepackage{booktabs}
\usepackage{multirow}
\usepackage{bm}
\usepackage{braket}
\usepackage{mathtools}
\usepackage{amsthm}

\newtheorem{proposition}{Proposition}

\newcommand{\Gr}{\mathrm{Gr}}
\newcommand{\Real}{\mathbb{R}}
\newcommand{\BigO}{\mathcal{O}}
\newcommand{\indic}{\mathbf{1}}
\newcommand{\etal}{\textit{et al.}}

\begin{document}

\title{Reading Orientation from Quantum Subspace Encodings}

\author{Andrea Gasparini}
\affiliation{Query Machines B.V., Delft, The Netherlands}
\author{Diego Iacopetta}
\affiliation{Query Machines B.V., Delft, The Netherlands}

\date{3 December 2026}

\begin{abstract}
Grassmann manifold features represent a set of $k$ vectors by the subspace they span and are used in machine learning. On a quantum computer this subspace can be encoded as a $k$-fermion state whose amplitudes are its Pl\"ucker coordinates, prepared with $\BigO(k^2 r)$ Givens rotations. The encoding loses the orientation of the subspace: two sets of vectors that span the same subspace with opposite orientation (for example $V$ and $-V$ for three vectors) give states that differ only by a global phase, so no measurement on a single state can tell them apart. We ask which readout procedures can recover the orientation and at what cost.

We report four linked results. First, we prove that if the input distribution is symmetric under $V \mapsto -V$ and the label flips sign under it, any classifier using only features unchanged by $V \mapsto -V$ has expected accuracy exactly $1/2$. These features include all pairwise ($k{=}2$) Pl\"ucker coordinates and all measured probabilities. Experiments confirm this: a $\Gr(3, r)$ linear model with 21 parameters reaches $98.7\%$ on a 3-body orientation task where pairwise models and 4-layer Transformers stay at chance. Second, we give an accounting of what each readout delivers and costs. Reconstructing the full histogram has a cost set by the feature dimension $\binom{r}{k}$, and a coverage bound quantifies the regime: on sampled $\Gr(5, 32)$ frames, $1{,}024$ shots give an empirical histogram with total variation distance of about $0.94$, of which $0.78$ is forced by the bound alone. Third, on IBM Kingston (Heron r2, 156 qubits) the circuit reproduces the exact distribution of squared Pl\"ucker coordinates with classical fidelity $0.973 \pm 0.004$ for $\Gr(3, 8)$, with near-constant overhead across $k = 2, 3, 4$, while classical enumeration of the same features grows combinatorially. Fourth, for the narrower task of predicting orientation, interference against a phase-fixed reference reads the signed overlap directly: the Hadamard test reaches $90$--$100\%$ accuracy in simulation and $60\%$ on hardware, limited by the depth of controlled preparation, and a vacuum-reference circuit that removes the controlled gates reaches $94.2\%$ at $\Gr(3, 8)$ in noisy simulation at $4{,}096$ shots. A hardware test of this circuit is the open step.
\end{abstract}

\maketitle

\section{Introduction}
\label{sec:introduction}

Take three vectors $\bm{a}, \bm{b}, \bm{c} \in \Real^r$, list them in a fixed order, and form the matrix $V = [\bm{a}|\bm{b}|\bm{c}]$. The columns of $V$ and of $-V$ span the same 3-dimensional subspace, yet the two matrices carry opposite orientations: $\det(M(-V)) = -\det(MV)$ for every projection $M \in \Real^{3 \times r}$. A quantum computer can encode $V$ as a fermionic state whose amplitudes are the Pl\"ucker coordinates of the subspace. The states encoding $V$ and $-V$ differ only by a global phase, so their density matrices coincide, and no measurement performed on either state in isolation can recover the orientation (Section~\ref{sec:background}). The orientation is nevertheless present in the amplitudes, and it becomes readable the moment the state interferes with a phase-fixed reference. This paper maps, in theory and on IBM hardware, which access to a quantum subspace encoding is required to read orientation, and what each level of access costs.

The question has a concrete origin in machine learning on sequences. The Transformer architecture~\cite{vaswani2017attention} captures interactions among input elements through self-attention, which computes pairwise compatibility scores at cost $\BigO(L^2 d)$ per layer, where $L$ is the sequence length and $d$ the embedding dimension. Zhang~\cite{zhang2025grassmann} proposed a geometric alternative: flows on the Grassmann manifold $\Gr(2, r)$, in which groups of token embeddings define 2-dimensional subspaces of $\Real^r$ encoded via the Pl\"ucker embedding. This approach is limited to pairwise interactions ($k = 2$) because the embedding of $\Gr(k, r)$ produces $\binom{r}{k}$ features, each a $k \times k$ determinant, and for $k > 2$ this cost grows combinatorially. Moving beyond pairs matters because volumes, orientations of triples, and higher-order dependencies are irreducibly $k$-body and cannot be decomposed into functions of pairs.

Quantum computation offers a direct route to higher $k$. The amplitudes of a $k$-fermion state on $r$ qubits in the Jordan-Wigner encoding are exactly the Pl\"ucker coordinates of the corresponding point on $\Gr(k, r)$~\cite{jordan1928paulische, kerenidis2022subspace}, and preparing this state requires $\BigO(k^2 r)$ gates, polynomial in $k$ and independent of $\binom{r}{k}$. Two prior works delimit our contribution. Kerenidis and Prakash~\cite{kerenidis2022subspace} introduced subspace states with minors as amplitudes and studied determinant sampling from them. Wolf and Shashua~\cite{wolf2003kernel} made explicit the identity between the inner product of two vectors of minors and a small determinant, together with the dependence of its sign on the choice of oriented basis. Our contribution concerns what measurement can and cannot extract from such encodings, the accounting of readout costs, and the validation of both on current hardware.

This work makes the dichotomy quantitative, in theory and on hardware. On the impossibility side, we prove that when the input distribution is symmetric under the inversion $V \mapsto -V$ and the label flips sign under it, every classifier that reads only inversion-even features, a class that contains all pairwise Pl\"ucker coordinates and all Born-rule probabilities of the encoded state, has expected accuracy exactly one half (Proposition~\ref{prop:separation}). The argument uses only parity, so it covers nonlinear and randomized classifiers alike, and because a global phase commutes with every unitary, no circuit appended before measurement escapes it. Benchmarks on synthetic tasks built to isolate the orientation confirm the prediction exactly and quantify its converse: a linear model reading order-3 features solves the task with a few dozen parameters, while pairwise models and Transformer baselines with thousands of times more parameters remain at chance (Section~\ref{sec:exp1}). These comparisons measure representational capacity under a deliberate task construction; they say nothing about performance on natural data.

The capability side is a question of readout, and we account for it output by output. The circuit prepares amplitudes, and what they cost to use depends on which classical quantity is requested. We distinguish four access levels, from the prepared state itself to the full histogram of outcome probabilities, give each its classical baseline, and prove an elementary coverage bound under which histogram reconstruction fails at realistic shot budgets once the feature dimension is large (Section~\ref{sec:architecture}). A typical-margin calculation extends the warning to the cheapest readout: for isotropic inputs even a single sign costs a shot budget that grows with the dimension, because the margins shrink with it. On IBM hardware we then validate what the accounting permits: the encoding circuit reproduces the exact distributions of squared Pl\"ucker coordinates with high fidelity and near-constant overhead in $k$ (Section~\ref{sec:exp3}), while the classical cost of enumerating the same features grows combinatorially (Section~\ref{sec:exp2} and Appendix~\ref{app:enum}).

For the narrower task of reading orientation, interference against a phase-fixed reference is the access level that suffices, and we measure its cost twice (Section~\ref{sec:sign_problem}). The Hadamard test resolves the task in simulation but pays a ${\sim}60\times$ depth overhead for controlled state preparation, which current noise converts into a modest hardware accuracy. We therefore construct a vacuum-reference circuit that removes the controlled gates entirely: the vacuum branch of a superposition replaces the ancilla, and for $k = 3$ the readout reduces to a single Pauli product. In noisy simulation at matched inputs and noise parameters, the shallow circuit recovers nearly all of the accuracy that the Hadamard test loses, and running it on hardware is the designated next experiment.

\section{Background and Motivation}
\label{sec:background}

Before presenting our architecture and experiments, we briefly review the mathematical framework that connects Grassmann manifolds to both sequence modeling and quantum computation. The purpose of this section is to make precise the claim that quantum hardware provides a natural substrate for Grassmannian feature computation, and to explain why this matters for machine learning.

\subsection{Grassmann Manifolds in Machine Learning}

The Grassmann manifold $\Gr(k, r)$ is the set of all $k$-dimensional linear subspaces of $\Real^r$. It appears naturally whenever one works with subspace representations: in video analysis~\cite{absil2008optimization}, in covariance-based image descriptors, and, as Zhang showed, in sequence modeling where groups of token embeddings define subspaces.

The \emph{Pl\"ucker embedding} provides a concrete coordinate system. Given $k$ vectors $\bm{z}_1, \ldots, \bm{z}_k \in \Real^r$ spanning a subspace, their Pl\"ucker coordinates are the $\binom{r}{k}$ determinants of all $k \times k$ sub-matrices of the basis matrix $V = [\bm{z}_1 | \cdots | \bm{z}_k]$:
\begin{equation}
p_S = \det(V_{S,:}), \quad S \subset [r],\; |S| = k.
\label{eq:plucker}
\end{equation}
These coordinates satisfy quadratic algebraic relations~\cite{hartshorne1977} that constrain them to a subvariety, providing a form of geometric regularization.

The reason $k > 2$ matters is that the Pl\"ucker coordinates of $\Gr(k, r)$ encode irreducible $k$-body geometric relationships. For $k = 2$, these are pairwise quantities like angles and oriented areas. For $k = 3$, they additionally capture volumes, orientations of triples, and linear dependencies among three vectors. These higher-order invariants arise naturally in structured data: in language, the meaning of a sentence often depends on the joint configuration of three or more tokens simultaneously, not on pairwise relationships alone.

\subsection{The Classical Bottleneck at $k > 2$}

Computing all $\binom{r}{k}$ Pl\"ucker coordinates requires evaluating $\binom{r}{k}$ determinants of size $k \times k$, for a total cost of $\BigO(\binom{r}{k} \cdot k^3)$. This grows combinatorially:
\begin{equation}
\binom{r}{k} = \frac{r!}{k!(r-k)!}.
\label{eq:classical_cost}
\end{equation}
For $r = 32$ and $k = 5$, this means $201{,}376$ determinants. For $r = 64$ and $k \geq 4$, the number exceeds available memory in practice. This combinatorial explosion is why Zhang's architecture, and all classical Grassmann-based methods, are restricted to $k = 2$.

\subsection{The Quantum-Grassmann Identity}

Quantum mechanics provides an alternative path. In the Jordan-Wigner encoding~\cite{jordan1928paulische}, $r$ fermionic modes are mapped to $r$ qubits. A state of $k$ ``fermions'' occupying $k$ of the $r$ modes is a superposition over all $\binom{r}{k}$ computational basis states with exactly $k$ qubits in $\ket{1}$:
\begin{equation}
\ket{\Psi} = \sum_{\substack{S \subset [r],\; |S| = k}} c_S \ket{S}.
\label{eq:slater}
\end{equation}
The amplitudes $c_S$ of this state are precisely the Pl\"ucker coordinates of the subspace spanned by the $k$ single-particle states~\cite{kerenidis2022subspace}; for the geometry of the Grassmannian itself we follow~\cite{edelman1998geometry}. The identification is exact: the algebra of antisymmetric tensor products that defines the Grassmannian coincides with the algebra of fermionic quantum states.

Preparing such a state from a given set of $k$ vectors requires a cascade of particle-conserving Givens rotations, at a total cost of $\BigO(k^2 r)$ two-qubit gates. Crucially, this cost depends polynomially on $k$ and is \emph{independent} of the exponentially growing Pl\"ucker dimension $\binom{r}{k}$. The quantum computer does not compute the coordinates one by one; it instantiates all of them simultaneously in the amplitudes of the quantum state.

This connection is the same one exploited in quantum chemistry, where the ground state of $k$ electrons in $r$ orbitals is a point on $\Gr(k, r)$ (a Slater determinant), and algorithms like the variational quantum eigensolver prepare and manipulate these states on quantum hardware~\cite{peruzzo2014vqe, kandala2017hardware, arute2020hartree}. Feynman's original vision for quantum computing~\cite{feynman1982simulating} was precisely to simulate systems whose state spaces grow exponentially, and fermionic subspaces are a canonical example. Our contribution is to apply this machinery to machine learning, using the Grassmannian as a \emph{feature space} for sequence modeling rather than as a physical state space.

\subsection{Orientation and Its Observability}
\label{sec:orientation}

We now make precise which part of the Grassmannian geometry a quantum measurement can see. Fix the following convention: given a full-rank $V \in \Real^{r \times k}$, compute the QR decomposition $V = QR$ with the diagonal of $R$ positive, and let
\begin{equation}
\phi(V) = \bm{q}_1 \wedge \cdots \wedge \bm{q}_k
\label{eq:phi}
\end{equation}
denote the unit vector of Pl\"ucker coordinates of the orthonormal factor $Q$. Under this convention $\phi$ is well defined, and it tracks orientation: swapping two columns of $V$ flips the sign of $\phi(V)$ for every $k \geq 2$, and the global inversion $V \mapsto -V$ flips it whenever $k$ is odd. The corresponding quantum states $\ket{\psi_V} = \sum_S \phi_S(V)\ket{S}$ for two matrices of opposite orientation differ by a global phase of $-1$, so their density matrices are identical.

This identity has a sharp operational consequence. Any measurement protocol applied to the state alone, including protocols that first apply an arbitrary unitary, that measure in rotated bases, or that consume many identically prepared copies, produces identical outcome statistics for $\ket{\psi_V}$ and $-\ket{\psi_V}$. The global orientation of a single encoded example is unobservable in principle. What remains observable are \emph{relative} phases: the phases among the coordinates of one state, and the phase of one state relative to a second state whose preparation circuit fixes a phase convention. The sign of the overlap $\braket{\psi_T | \psi_V}$ with such a reference state is a physical quantity, and Section~\ref{sec:sign_problem} measures it with a Hadamard test. Every readout of orientation in this paper is of this relative form; the global sign of an isolated encoding never is.

The same dichotomy has a classical counterpart that organizes our learning experiments. Call a feature map $\Phi$ \emph{inversion-even} if $\Phi(-V) = \Phi(V)$. All pairwise Pl\"ucker coordinates are homogeneous polynomials of degree 2 and are therefore inversion-even, and so are all squared magnitudes $|\phi_S(V)|^2$, which is exactly what Born-rule measurement of the isolated state delivers. Section~\ref{sec:exp1} turns this observation into an exact statement about classifiers.

\section{Architecture}
\label{sec:architecture}

We now describe the Quantum Grassmann Flow (QGF) architecture. The design is guided by two principles: the data encoding should produce a mathematically exact Grassmannian state, and the subsequent transformation should remain on the Grassmannian throughout. Unlike generic quantum feature maps whose expressivity depends on the choice of encoding strategy~\cite{schuld2021effect}, our approach is geometrically constrained by construction: the output is always a valid point on $\Gr(k, r)$.

\subsection{Circuit Construction}

The circuit operates on $r$ qubits regardless of $k$, using particle-conserving \texttt{SingleExcitation} gates that act on two qubits as:
\begin{equation}
\begin{aligned}
\ket{01} &\mapsto \cos(\theta/2)\ket{01} + \sin(\theta/2)\ket{10}, \\
\ket{10} &\mapsto \cos(\theta/2)\ket{10} - \sin(\theta/2)\ket{01},
\end{aligned}
\label{eq:single_excitation}
\end{equation}
while leaving $\ket{00}$ and $\ket{11}$ unchanged. Because these gates preserve the Hamming weight of the state, the circuit output is guaranteed to remain in the $k$-particle sector, which corresponds to $\Gr(k, r)$.

The full pipeline consists of six steps:

\textbf{Step 1 (Classical): Token reduction.} Each token embedding $\bm{h}_t \in \Real^d$ is linearly projected to a representation $\bm{z}_t \in \Real^r$.

\textbf{Step 2 (Classical): Givens angle computation.} Given $k$ selected token vectors, we form the matrix $V \in \Real^{r \times k}$, compute its QR decomposition with the diagonal of $R$ positive (the convention of Eq.~\ref{eq:phi}), and extract the Givens rotation angles that parameterize the orthogonal factor $Q$. The prepared state encodes $Q$ alone: the column norms and the volume factor $|\det R|$ do not enter the circuit. When a task depends on them, such as the volume task of Section~\ref{sec:exp1}, they are available classically from $R$ at no additional cost, and we state explicitly which models receive them.

\textbf{Step 3 (Quantum): Slater determinant preparation.} Starting from $\ket{1^k 0^{r-k}}$, we apply the Givens cascade from Step 2. The resulting state encodes the data vectors as a point on $\Gr(k, r)$ whose amplitudes are the Pl\"ucker coordinates (Eq.~\ref{eq:plucker}).

\textbf{Step 4 (Quantum): Variational flow.} We apply $D$ additional layers of trainable Givens rotations. A distinction matters here. Particle-number conservation alone keeps the state in the Hamming-weight-$k$ sector, and that sector also contains states of Slater rank greater than one, which lie off the Grassmannian. Remaining on $\Gr(k, r)$ requires the stronger property that every gate implements a one-body (orbital) rotation: products of Givens rotations have this property, since they act on the single-particle basis and map Slater determinants to Slater determinants. Our variational layers are composed of such one-body rotations between adjacent modes only, so the state remains a valid point on $\Gr(k, r)$ throughout; rotations between non-adjacent modes would additionally require Jordan-Wigner parity strings for their action on the multi-particle sector to remain a one-body rotation.

\textbf{Step 5 (Quantum $\to$ Classical): Feature extraction.} We measure in the computational basis over $N_{\text{shots}}$ repetitions, post-select the Hamming-weight-$k$ outcomes, and renormalize within that sector, obtaining an estimate of the $\binom{r}{k}$ probabilities as a feature vector $\bm{g} \in \Real^{\binom{r}{k}}$. All distributional metrics reported in this paper are computed on these renormalized sector probabilities; out-of-sector counts are removed by the post-selection and their fraction is a diagnostic of leakage.

\textbf{Step 6 (Classical): Fusion and classification.} The quantum features are combined with the original hidden state and processed by a classical head.

Every quantitative result in this paper is produced by fully specified components: the encoding circuit of Steps 2--3, variational layers of one-body rotations as in Step 4, and linear or standard feed-forward heads trained on the extracted features. The fusion mechanism of Step 6 belongs to the surrounding sequence architecture and is not used in any experiment reported here.

\subsection{Readout Accounting: What Leaves the Circuit, and at What Cost}
\label{sec:readout}

The circuit of Step 3 prepares amplitudes; it does not hand the experimenter a classical list of coordinates. Any comparison with classical computation must therefore state which output is requested. Four outputs are relevant in this paper, with sharply different costs.

\textbf{(a) The prepared state.} Cost $\BigO(k^2 r)$ gates. The state is a resource for further quantum processing, such as sampling or the interference readout of Section~\ref{sec:sign_problem}; by itself it contains no classical numbers.

\textbf{(b) One sample from the squared-coordinate distribution.} One preparation and one measurement yield a sample $S \sim |\phi_S(V)|^2$. The classical counterpart is sampling from a projection determinantal point process with kernel $QQ^\top$, which is also polynomial~\cite{kulesza2012dpp}; neither side pays the $\binom{r}{k}$ enumeration.

\textbf{(c) An estimate of a linear functional of the probabilities.} A score of the form $\sum_S w_S\, p_S$ is estimated directly as the sample mean of $w_S$ over measured outcomes; for bounded weights the precision is governed by the variance of $w_S$ and the shot count, independent of the dimension $\binom{r}{k}$. This is the concrete route for tasks that can be written on probabilities.

\begin{figure}[t]
\centering
\includegraphics[width=\columnwidth]{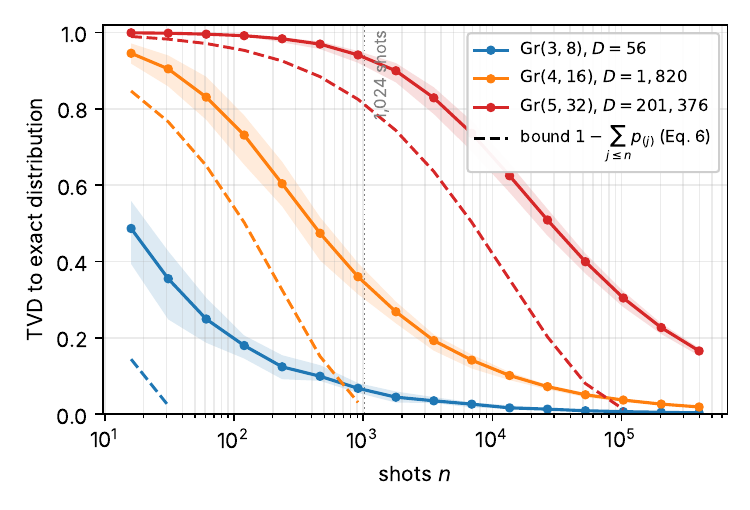}
\caption{\textbf{Histogram readout cost and the coverage bound.} Empirical TVD between the $n$-shot multinomial histogram and the exact $|\text{Pl\"ucker}|^2$ distribution, under ideal sampling from random frames (shaded: min--max over frames; 10 frames for $\Gr(3,8)$ and $\Gr(4,16)$, 5 for $\Gr(5,32)$). Dashed curves show the coverage lower bound of Eq.~\ref{eq:tvd_bound}. At $\Gr(3,8)$ the hardware regime of Section~\ref{sec:exp3} is benign. At $\Gr(5,32)$, $1{,}024$ shots reach at most $0.51\%$ of the $D = 201{,}376$ outcomes and the bound alone forces $\mathrm{TVD} \geq 0.78$.}
\label{fig:tvd_bound}
\end{figure}

\textbf{(d) The full histogram.} Reconstructing all $\binom{r}{k} = D$ probabilities is the output whose cost is set by $D$ directly. The empirical histogram $\hat{\bm{p}}$ after $n$ shots is supported on at most $n$ outcomes, so, ordering the true probabilities $p_{(1)} \geq \cdots \geq p_{(D)}$,
\begin{equation}
\mathrm{TVD}(\bm{p}, \hat{\bm{p}}) \;\geq\; \bm{p}(\text{unobserved}) \;\geq\; 1 - \sum_{j=1}^{n} p_{(j)},
\label{eq:tvd_bound}
\end{equation}
taking as the event in the definition of TVD the set of outcomes that never appeared (the unobserved set). For arbitrary distributions over $D$ outcomes, the minimax cost of reconstruction to TVD $\varepsilon$ at constant confidence is $\Theta(D/\varepsilon^2)$ samples~\cite{canonne2020short}; Slater distributions form a structured family, so a parametric estimator can in principle do better, but the empirical-histogram bound of Eq.~\ref{eq:tvd_bound} already fixes the scale of the problem. Fig.~\ref{fig:tvd_bound} quantifies both regimes by ideal sampling from exact $|\text{Pl\"ucker}|^2$ distributions. At $(r, k) = (8, 3)$, $D = 56$ and the TVD falls below $0.1$ near $1{,}024$ shots, which is the regime of our hardware experiments. At $(32, 5)$, $D = 201{,}376$: the same $1{,}024$ shots can touch at most $0.51\%$ of the outcomes, the coverage bound alone forces $\mathrm{TVD} \geq 0.78$, and the empirical value is ${\sim}0.94$. Full-histogram readout is excluded there, and a task must be expressed through outputs (a)--(c) or through the interference readout of Section~\ref{sec:sign_problem}. The oriented determinant task of Section~\ref{sec:exp1} requires the latter.

The cheaper outputs carry a dimension dependence of their own, through the margin rather than through a sum over outcomes. For isotropic inputs and a normalized reference $T$, choose axes in which $T$ coincides with a Pl\"ucker basis element: the permutation symmetry of the input law gives every coordinate of $\phi(V)$ the same second moment, their squares sum to one, and therefore
\begin{equation}
\mathbb{E}_V\!\left[\braket{\phi(T), \phi(V)}^2\right] = \frac{1}{D}.
\label{eq:margin_moment}
\end{equation}
The root-mean-square overlap is $1/\sqrt{D}$, and estimating the sign of an overlap of that size from independent shots takes a budget of order $D$ at fixed confidence. Moving from the histogram to a single overlap removes the need to estimate $D$ probabilities, and the margin then sets the cost of the one decision that remains. Eq.~\ref{eq:margin_moment} fixes a typical margin only; the accuracy at a given shot budget depends on the whole margin distribution, which the margin-resolved comparison of Section~\ref{sec:vacuum} begins to measure.

\subsection{Why $k$ is a Free Parameter on Quantum Hardware}

The central asymmetry between classical and quantum computation for this task is captured in Table~\ref{tab:gate_count}. At fixed $r$, increasing $k$ from 2 to 5 costs $2.4\times$ more quantum gates but requires $406\times$ more classical feature computations. The quantum circuit ``does not know'' how many Pl\"ucker coordinates it is computing; the cost depends only on how many Givens rotations are needed to parameterize the point on $\Gr(k, r)$.

\begin{table}[t]
\centering
\caption{Quantum gate cost vs. classical feature dimension at $r = 32$.}
\label{tab:gate_count}
\begin{tabular}{@{}rrrrc@{}}
\toprule
$k$ & CZ gates & $\binom{32}{k}$ features & Ratio to $k{=}2$ \\
\midrule
2 & 122 & 496 & $1.0\times$ \\
3 & 180 & 4{,}960 & $10\times$ \\
4 & 236 & 35{,}960 & $72.5\times$ \\
5 & 290 & 201{,}376 & $406\times$ \\
\bottomrule
\end{tabular}
\end{table}

\section{Experiment 1: Higher $k$ is Necessary and Sufficient}
\label{sec:exp1}

The first question we need to answer is whether higher-order Grassmannian features actually capture structures that lower-order features cannot. If pairwise features were always sufficient, there would be no reason to pursue $k > 2$ regardless of computational cost. We address this question by constructing tasks where the label depends on an irreducible $k$-body geometric invariant and verifying that only the matching Grassmannian order can solve them.

\subsection{Task Design}

We design four binary classification tasks, each depending on a different geometric invariant:

The \textbf{3-body determinant} task assigns the label $y = \indic[\det(MV) > 0]$ for a fixed random $M \in \Real^{3 \times r}$ and data matrix $V \in \Real^{r \times 3}$. By the Cauchy-Binet formula, $\det(MV) = \sum_{|S|=3} \det(M_{:,S}) \cdot \det(V_{S,:})$, which is a linear combination of $k = 3$ Pl\"ucker coordinates.

The \textbf{volume threshold} task classifies based on whether the 3-dimensional volume $\sqrt{\det(V^\top V)}$ exceeds a threshold.

The \textbf{cyclic orientation} task classifies the clockwise/counterclockwise ordering of three vectors projected onto a fixed 2D plane.

The \textbf{4-body determinant} task is analogous to the 3-body task but uses $M \in \Real^{4 \times r}$ and four input vectors, requiring $k = 4$ features.

The reason we include multiple tasks is to demonstrate that the separation between Grassmannian orders is not an artifact of a single task construction. Each task exercises a different geometric property, from signed determinants to unsigned volumes to projected orientations. We state the design choice explicitly: these benchmarks are constructed to isolate a chosen geometric invariant, and the clean separations below should be read as tests of representational capacity under that construction. Two bookkeeping points apply throughout. First, inputs are drawn from a distribution invariant under the global inversion $V \mapsto -V$, which is the symmetry that Proposition~\ref{prop:separation} exploits. Second, classical Pl\"ucker features are computed from $V$ directly and are unnormalized, so they carry the volume factor $|\det R|$; the quantum state carries the normalized coordinates of $Q$ (Section~\ref{sec:architecture}). The volume task is therefore solved by the unnormalized classical features, and a quantum model would need $|\det R|$ supplied by the classical branch.

\begin{proposition}[Exact Chance Level for Inversion-Even Features]
\label{prop:separation}
Let $V = [\bm{z}_a | \bm{z}_b | \bm{z}_c] \in \Real^{r \times 3}$ have full rank almost surely, let $M \in \Real^{3 \times r}$ be fixed with $\Pr[\det(MV) = 0] = 0$, and let the label be $y(V) = \mathrm{sign}(\det(MV))$. Assume the input distribution is invariant under $V \mapsto -V$. Then:
(i) by the Cauchy-Binet formula,
\[
\det(MV) = \textstyle\sum_{|S|=3} \det(M_{:,S})\det(V_{S,:}),
\]
a linear score in the $\binom{r}{3}$ Pl\"ucker coordinates of $\Gr(3, r)$, and $y$ is the sign of this score;
(ii) let $\Phi$ be any inversion-even feature map, $\Phi(-V) = \Phi(V)$, and let $h$ be any classifier, possibly nonlinear and randomized, that depends on $V$ only through $\Phi(V)$; then the expected accuracy of $h$ is exactly $1/2$;
(iii) part (ii) applies in particular to every classifier on the pairwise Pl\"ucker coordinates of the three input pairs, and to every classifier on the measured probabilities $|\phi_S(V)|^2$ of Section~\ref{sec:architecture}.
\end{proposition}

\begin{proof}
Part (i) is the Cauchy-Binet formula. For part (ii), under $V \mapsto -V$ every inversion-even feature is unchanged, while the label flips: $\det(M(-V)) = (-1)^3 \det(MV)$. Writing $\mathrm{Acc}(h) = \mathbb{E}\,\indic[h(\Phi(V)) = y(V)]$ and substituting $V \mapsto -V$, which leaves the input law invariant,
\begin{align*}
\mathrm{Acc}(h) &= \mathbb{E}\,\indic\big[h(\Phi(-V)) = y(-V)\big] \\
&= \mathbb{E}\,\indic\big[h(\Phi(V)) = -y(V)\big] = 1 - \mathrm{Acc}(h),
\end{align*}
so $\mathrm{Acc}(h) = 1/2$. Internal randomness of $h$ is independent of $V$ and passes through the same identity. For part (iii), each pairwise coordinate $p_{ij}^{(ab)} = z_i^{(a)} z_j^{(b)} - z_j^{(a)} z_i^{(b)}$ is a homogeneous polynomial of degree 2, hence inversion-even, and $|\phi_S(-V)|^2 = |\phi_S(V)|^2$ by Section~\ref{sec:orientation}.
\end{proof}

\noindent\textit{Remark (scope).} The proof uses only parity, so four boundaries of the result deserve to be stated. First, the argument extends verbatim to any odd $k$ with inversion-even features. Second, for the 4-body task the global inversion preserves the label, since $(-1)^4 = 1$; the failure of $k{=}3$ features on that task in Fig.~\ref{fig:multi_task} is an empirical finding, and we do not claim a universal hierarchy by order. Third, the volume and cyclic orientation labels are themselves inversion-even, so the proposition does not constrain those tasks either; the failures of $k{=}2$ models there are empirical findings as well. Fourth, models that read the raw matrix $V$, such as the raw-vector MLP and the Transformer on tokens, are outside the premise of part (ii), and their results in Table~\ref{tab:anello1} are empirical. Compared with a degree-counting argument under the Gaussian measure, the symmetry argument is both stronger, since it covers all measurable functions of the features rather than polynomials of bounded degree, and more portable, since it needs only inversion symmetry of the input law. Part (iii) also fixes in advance the outcome of Section~\ref{sec:sign_problem}: any classifier trained on Born-rule probabilities of isolated encodings sits at exact chance on this task, on ideal hardware as on noisy hardware.

\noindent\textit{Remark (reading the tables).} Proposition~\ref{prop:separation} predicts expected test accuracy of exactly $50\%$ for the $\Gr(2, r)$ models in Table~\ref{tab:anello1}, and the table agrees within sampling error under the validation-based protocol above. A mirrored test set makes the prediction exact rather than statistical: on pairs $(V, -V)$, any deterministic classifier on inversion-even features classifies exactly one element of each pair correctly, so its paired-set accuracy is $50\%$ identically, with no sampling variance. We ran this evaluation: every trained $\Gr(2, r)$ model, linear and deep, at both $r$ values and all 10 seeds, scores exactly $50.00\%$ on the mirrored set.

\subsection{Results}

We compare six models: $\Gr(2, r)$ with a linear classifier, $\Gr(2, r)$ with a deep MLP ($39$K parameters), $\Gr(3, r)$ linear, $\Gr(4, r)$ linear, a deep MLP on raw vectors ($36$K parameters), and a Transformer encoder with $1, 2, 4$ layers. All experiments use $r \in \{6, 8\}$, with $5{,}000$ training samples, $1{,}000$ validation samples and $1{,}000$ test samples per seed, and 10 independent seeds with Wilcoxon signed-rank tests. Checkpoints are selected on the validation set (best validation accuracy over 50 epochs), and the test set is evaluated once, on the selected checkpoint.

\begin{table}[t]
\centering
\caption{Experiment 1: 3-body task accuracy (mean $\pm$ std, 10 seeds). Checkpoints selected on a held-out validation set; single final test evaluation.}
\label{tab:anello1}
\begin{tabular}{@{}lrcc@{}}
\toprule
Model & Params & $r = 6$ & $r = 8$ \\
\midrule
Gr(2,r) linear & 46 / 85 & $49.8 \pm 1.0\%$ & $50.7 \pm 0.9\%$ \\
Gr(2,r) deep & 39K / 44K & $49.5 \pm 1.6\%$ & $50.0 \pm 1.7\%$ \\
\textbf{Gr(3,r) linear} & \textbf{21 / 57} & $\bm{98.7 \pm 0.4\%}$ & $\bm{98.1 \pm 0.5\%}$ \\
MLP deep & 36K / 36K & $85.5 \pm 1.0\%$ & $77.6 \pm 1.1\%$ \\
Transformer 4L & 135K / 135K & $48.6 \pm 1.6\%$ & $50.2 \pm 1.7\%$ \\
\bottomrule
\end{tabular}
\vspace{0.3em}

\footnotesize{Params shown as $r{=}6$ / $r{=}8$. Wilcoxon signed-rank test (Gr(3) vs. best Gr(2)): $p = 9.77 \times 10^{-4}$ for both $r$ values. The Gr(2,r) deep model achieves ${\sim}100\%$ training accuracy but ${\sim}50\%$ test accuracy, confirming pure memorization.}
\end{table}

Table~\ref{tab:anello1} shows the single-task results. The separation is stark: the $\Gr(3, r)$ linear model with 21 parameters outperforms every model reading pairwise features by $47$ percentage points or more. The strongest baseline reading the raw vectors, the deep MLP, trails it by $13.2$ points at $r = 6$ and $20.5$ at $r = 8$ while using about $1{,}700\times$ more parameters, an informative comparison in its own right, since it shows how much of the invariant a generic model recovers from the raw input. The Wilcoxon signed-rank test ($p = 9.77 \times 10^{-4}$) confirms statistical significance across all 10 seeds. A particularly revealing diagnostic is that the $\Gr(2, r)$ deep model achieves near-perfect training accuracy while remaining at chance on the test set, which is the signature of memorization in the absence of the necessary features.

\begin{figure}[t]
\centering
\includegraphics[width=\columnwidth]{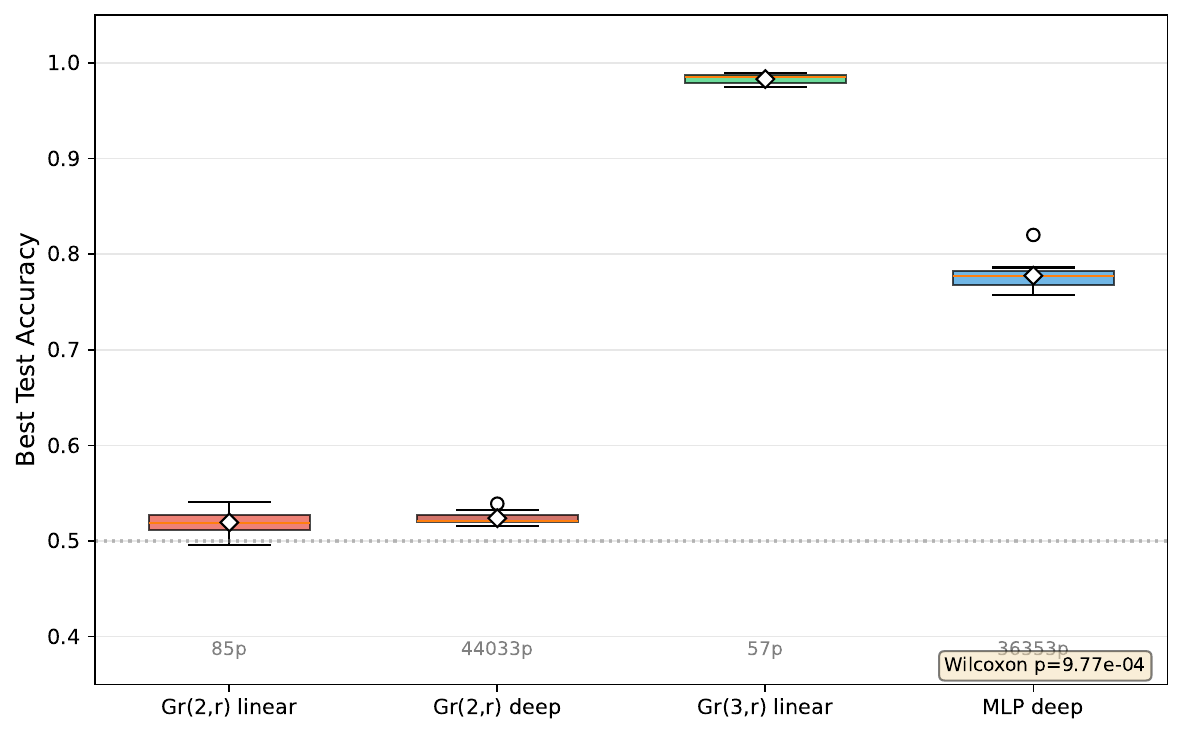}
\caption{\textbf{3-body task accuracy distribution ($r = 8$, 10 seeds).} The $\Gr(3, r)$ linear model (57 parameters) shows both the highest median and the smallest variance. The $\Gr(2, r)$ deep model (44K parameters) is indistinguishable from chance, with its interquartile range centered on $52\%$.}
\label{fig:boxplot}
\end{figure}

Fig.~\ref{fig:boxplot} shows the full distribution over seeds. The near-zero variance of the $\Gr(3, r)$ model confirms that the result is robust and not dependent on favorable initialization.

\begin{figure}[t]
\centering
\includegraphics[width=\columnwidth]{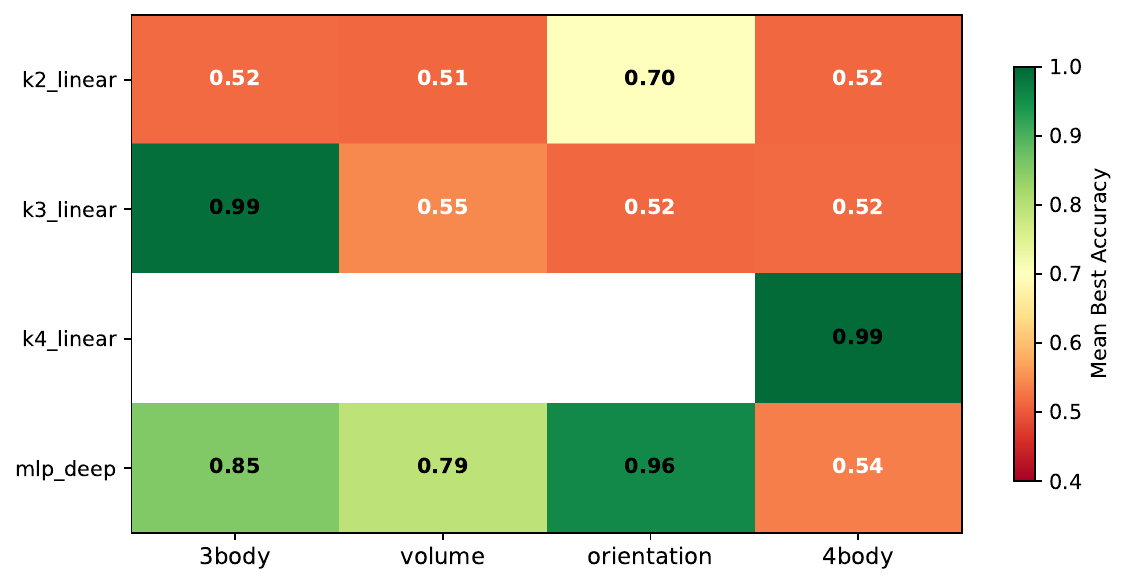}
\caption{\textbf{Multi-task $k$-separation ($r = 6$, 10 seeds).} Each row is a model, each column a task. The block-diagonal structure shows that each Grassmannian order $k$ solves exactly the tasks of that order: $k{=}3$ features solve 3-body tasks (99\%) but not the 4-body task (52\%), while $k{=}4$ features solve the 4-body task (99\%). The deep MLP partially approximates 3-body structure (85\%) but fails on 4-body (54\%).}
\label{fig:multi_task}
\end{figure}

Fig.~\ref{fig:multi_task} presents the multi-task heatmap. The block-diagonal pattern is striking: each Grassmannian order acts as a key that unlocks exactly the tasks of the corresponding complexity. This is not simply a matter of adding more parameters. The $\Gr(2, r)$ deep model has $39{,}000$ parameters and sits at chance on the 3-body task ($49.5 \pm 1.6\%$). The $\Gr(3, r)$ linear model has 21 parameters and achieves $98.7\%$.

\begin{figure}[t]
\centering
\includegraphics[width=\columnwidth]{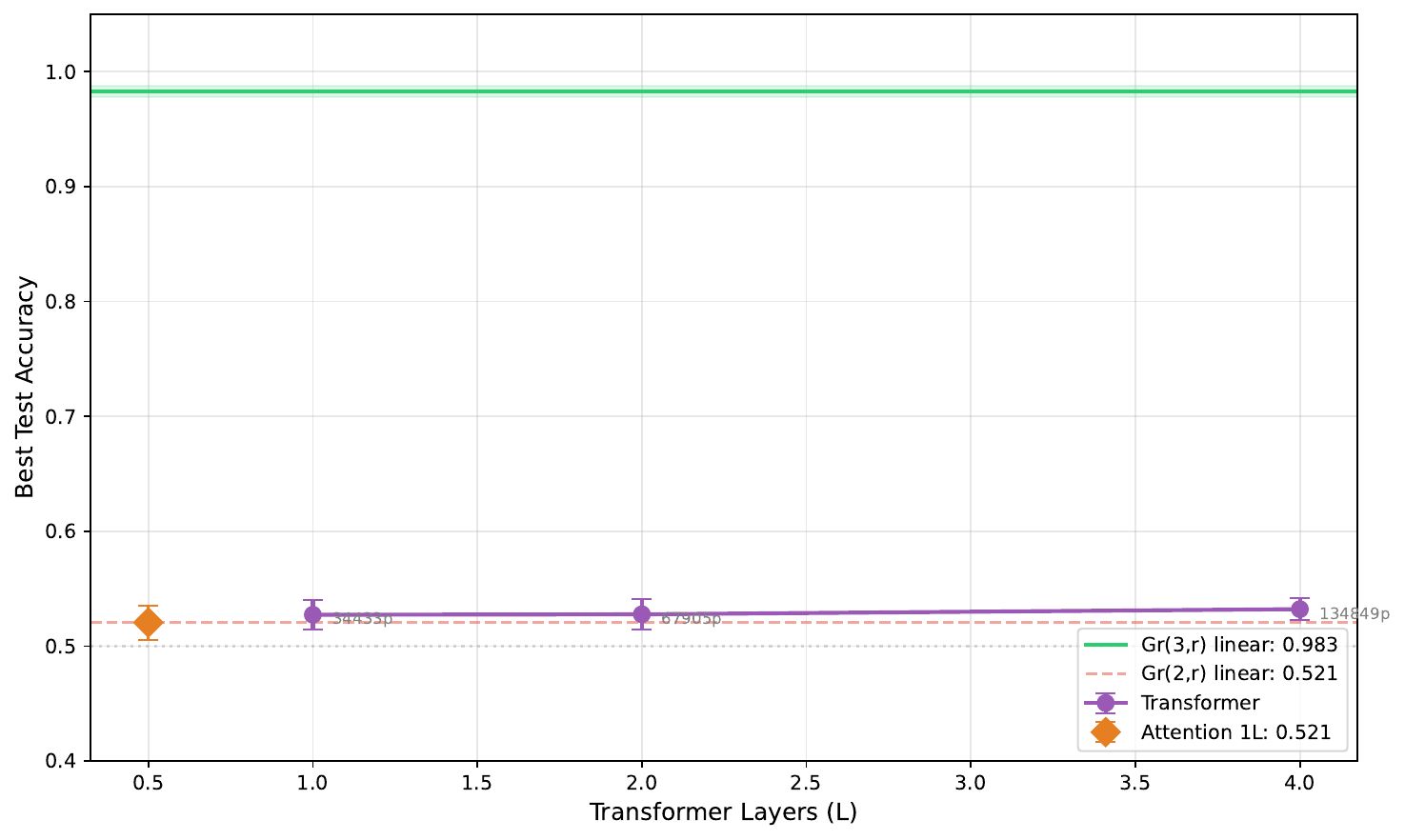}
\caption{\textbf{Transformer baseline on the 3-body task ($r = 8$).} A Transformer encoder with up to 4 layers and $134{,}721$ parameters remains at chance on this constructed task ($50.2 \pm 1.7\%$ at 4 layers under validation-based checkpoint selection). The $\Gr(3, r)$ linear model (57 parameters, green line) solves the same task with $2{,}363\times$ fewer parameters. The Transformer reads the raw tokens and sits outside the premise of Proposition~\ref{prop:separation}: the gap is an empirical statement about the statistical efficiency of the two representations on this task.}
\label{fig:transformer}
\end{figure}

Fig.~\ref{fig:transformer} addresses a natural objection: perhaps self-attention, through composition across layers, can implicitly construct higher-order features. The Transformer reads the raw tokens, so it sits outside the premise of Proposition~\ref{prop:separation}, and in principle, being a universal approximator at sufficient depth and width, it could represent the degree-3 invariant. Its result is therefore an empirical one about statistical efficiency: on these constructed tasks, a 4-layer Transformer with $134{,}721$ parameters sits at chance ($50.2 \pm 1.7\%$ at $r = 8$, $48.6 \pm 1.6\%$ at $r = 6$), while the $\Gr(3, r)$ linear model solves the task with 57 parameters, because the representation hands the classifier the exact invariant the label depends on. Building a degree-3 polynomial from compositions of the degree-2 operations inside attention requires depth, width, and data that these experiments do not supply.

\subsection{Sequence-Framed Task: Needle in Haystack}

The experiments above operate on isolated tuples of vectors rather than on sequences. To test whether Grassmannian features can extract $k$-body structure from sequential data, we embed the 3-body classification task within a sequence of $L$ tokens in $\Real^r$. Three ``signal'' tokens at fixed but unknown positions determine the label; all remaining $L - 3$ tokens are Gaussian noise distractors. The model must both identify which tokens matter and compute the 3-body relation.

\begin{figure}[t]
\centering
\includegraphics[width=\columnwidth]{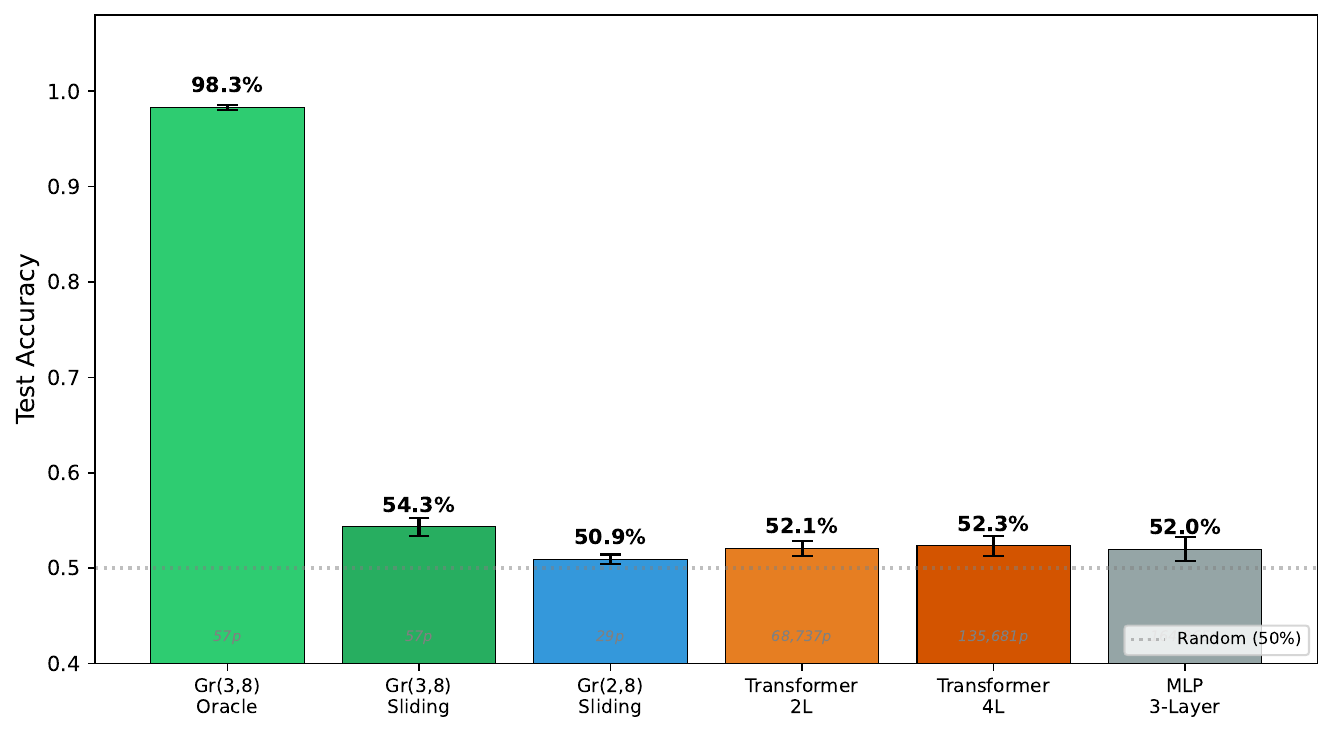}
\caption{\textbf{Needle-in-haystack sequence classification ($L{=}16$, $r{=}8$, 5 seeds).} With oracle position knowledge, Gr(3,8) achieves 98.3\% with 57 parameters. Without it, the Gr(3,8) sliding window (54.3\%) is the only model extracting signal above all baselines (${\sim}51\%$), despite using $2{,}380\times$ fewer parameters than the 4-layer Transformer.}
\label{fig:sequence_main}
\end{figure}

\begin{figure}[t]
\centering
\includegraphics[width=\columnwidth]{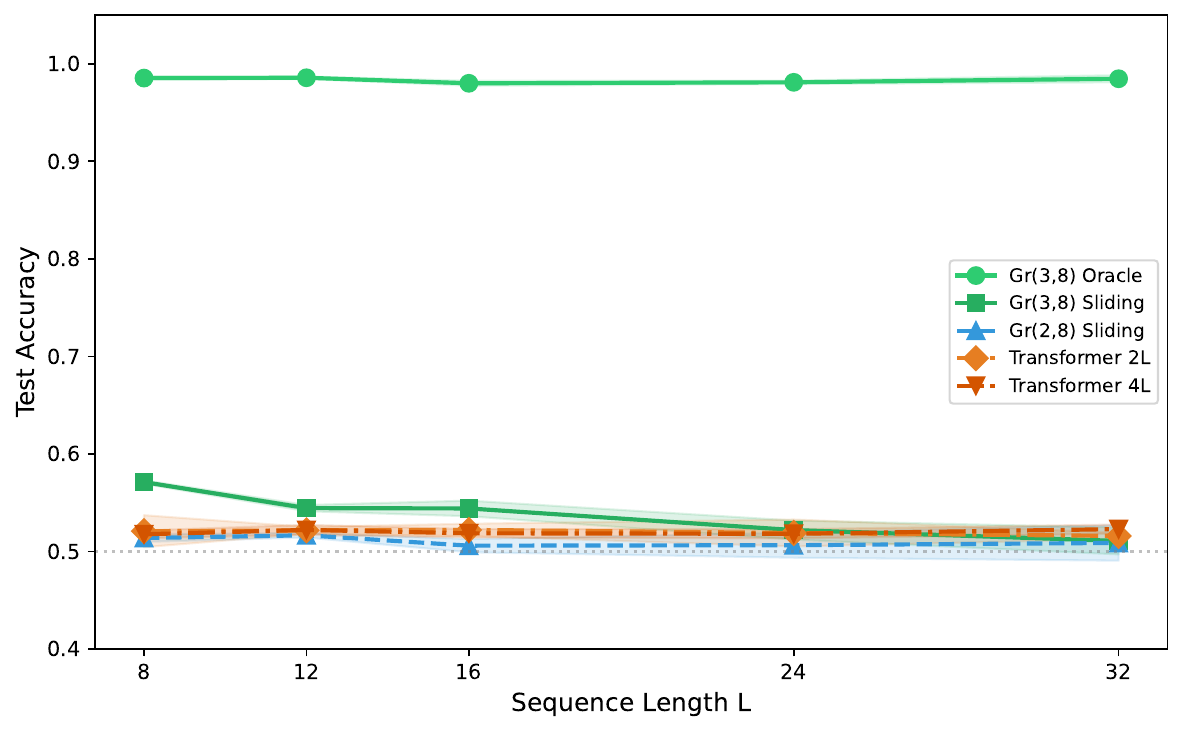}
\caption{\textbf{Accuracy vs.\ sequence length for the needle-in-haystack task.} The oracle model is invariant to $L$ because it accesses signal tokens directly. The Gr(3,8) sliding window extracts partial signal at short sequences ($57\%$ at $L{=}8$) that degrades toward chance as the search space grows. No other model exceeds chance at any length.}
\label{fig:sequence_scaling}
\end{figure}

Fig.~\ref{fig:sequence_main} shows results at $L = 16$. The $\Gr(3, 8)$ model with oracle position access achieves $98.3\%$ (57 parameters), confirming that the underlying 3-body structure is present. Without position knowledge, the $\Gr(3, 8)$ sliding window model achieves $54.3\%$, which is modest but is the only model that extracts any signal above chance; all other models, including Transformers with over $135{,}000$ parameters, remain at ${\sim}51$--$52\%$.

Fig.~\ref{fig:sequence_scaling} shows how accuracy varies with sequence length. The sliding window signal degrades from $57\%$ at $L = 8$ to $51\%$ at $L = 32$, consistent with the growing combinatorial search space of possible signal positions. This result illustrates both the potential and the current limitation of Grassmannian features on sequences: the correct features exist but discovering \emph{which} tokens to group remains a challenge for simple aggregation strategies. More sophisticated grouping mechanisms, such as learned attention over Grassmannian features or hierarchical pooling, are a natural direction for future work.

\section{Experiment 2: The Classical Scaling Wall}
\label{sec:exp2}

Having established that higher-$k$ features are useful, we now quantify why classical computation of these features becomes impractical. The goal is to separate the \emph{architectural} question (``is $k > 2$ useful?'') from the \emph{computational} question (``can we compute $k > 2$ features efficiently?''). Following the readout accounting of Section~\ref{sec:readout}, every comparison in this section is made at matched output: Table~\ref{tab:matched_output} states, for each output a task may request, the classical baseline and the quantum cost items that a fair comparison must include.

\begin{table}[t]
\centering
\caption{Classical and quantum accounting at matched output.}
\label{tab:matched_output}
\footnotesize
\begin{tabular}{@{}p{2.0cm}p{2.9cm}p{2.9cm}@{}}
\toprule
Requested output & Classical baseline & Quantum accounting \\
\midrule
All probabilities $|\phi_S|^2$ & Enumeration of squared minors, batched implementation, measured time and memory & State preparation plus full-histogram readout; shots set by Eq.~\ref{eq:tvd_bound}, $\Theta(D/\varepsilon^2)$ in general \\
\addlinespace
All signed coordinates $\phi_S$ & Enumeration of minors, same cost & Histogram yields magnitudes only; each sign needs interference against a phase reference (Sec.~\ref{sec:sign_problem}), $D$ overlap estimates \\
\addlinespace
One sample from the squared-minor distribution & Projection DPP sampler with kernel $QQ^\top$~\cite{kulesza2012dpp} & One preparation, one measurement, post-selection discards counted per valid sample \\
\addlinespace
One prediction with known reference $T$ & $\det(Q_T^\top Q_V)$ in $\BigO(rk^2 + k^3)$ given the bases & Preparation of data and reference, compilation, shots to matched error probability \\
\addlinespace
A rule learned from labels & Oriented kernel $K(V, U) = \det(Q_V^\top Q_U)$; factorized model with score $\det(W^\top Q_V)$ & Same split and same teacher information; training and prediction costs counted separately \\
\bottomrule
\end{tabular}
\end{table}

We benchmark the wall-clock cost of computing all $\binom{r}{k}$ Pl\"ucker coordinates classically for $r \in \{4, \ldots, 128\}$ and $k \in \{2, \ldots, 6\}$, using two implementations: a Python loop over combinatorial subsets and a batched NumPy baseline. Both exhibit the same scaling exponent, confirming the bottleneck is combinatorial rather than implementational.

\begin{figure}[t]
\centering
\includegraphics[width=\columnwidth]{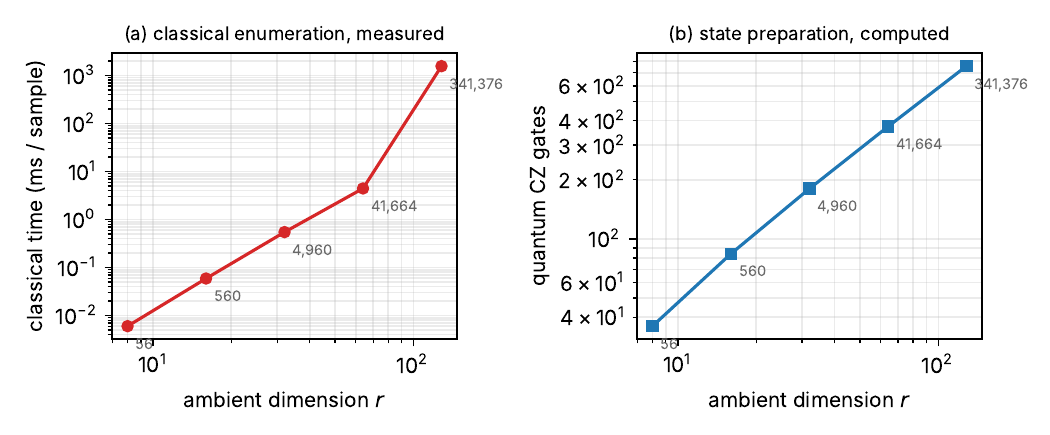}
\caption{\textbf{Enumeration cost and preparation cost at matched features.} (a) Measured CPU time per sample for computing all $\binom{r}{3}$ Pl\"ucker coordinates classically. (b) CZ count of the preparation circuit, computed from the circuit construction. Annotations give the feature dimension $\binom{r}{3}$ at each point. The two panels carry different units and deliver different outputs, a classical list against a prepared state; task-level conclusions go through Table~\ref{tab:matched_output}.}
\label{fig:classical_quantum}
\end{figure}

To address the concern that our baselines might not include a classical model with the \emph{same} features, we also benchmark the classical $\Gr(3, r)$ pipeline directly: computing all $\binom{r}{3}$ determinants on CPU and using them for classification. This model achieves identical accuracy to the amplitude-level circuit simulation at small $r$ (both deliver the same features), confirming the task design, but its cost grows as $\BigO(\binom{r}{3} \cdot k^3)$. At $r = 128$, classical $\Gr(3, r)$ computation takes $1{,}562$~ms per sample while the quantum circuit requires only 756 CZ gates (Fig.~\ref{fig:classical_quantum}). The two numbers describe different outputs, a classical list against a prepared state, which is why we report them side by side as an enumeration-versus-preparation comparison and route task-level conclusions through Table~\ref{tab:matched_output}.

Beyond this baseline, we benchmark relative costs (the ratio $\text{cost}(k)/\text{cost}(k{=}2)$ for both sides, a unit-free comparison that reaches $10^7\!\times$ classically at $r = 128$, $k = 6$ against ${\sim}3\times$ quantumly) and absolute wall-clock estimates. Both are enumeration-versus-preparation comparisons: they measure the cost of producing the features, and an end-to-end task additionally pays the readout costs of Section~\ref{sec:readout}, which at $1{,}024$ shots exclude histogram readout precisely at the scales where enumeration becomes expensive (Fig.~\ref{fig:tvd_bound}). We therefore draw no crossover prediction from them, and collect the benchmark figures, with their provenance, in Appendix~\ref{app:enum}. At current hardware parameters, classical computation is faster at every scale we can test.

\section{Experiment 3: Hardware Validation on IBM Kingston}
\label{sec:exp3}

The theoretical argument and simulation results above would be incomplete without validation on real quantum hardware. Noise, crosstalk, and connectivity constraints can degrade quantum states in ways that simplified noise models do not capture. To address this, we execute all critical experiments on IBM Kingston, a 156-qubit Heron r2 processor. Circuits are developed in PennyLane~\cite{bergholm2018pennylane}, translated to Qiskit~\cite{qiskit2024} for hardware execution, and verified to match at machine precision ($5.55 \times 10^{-17}$) via statevector comparison.

\subsection{Protocol}

We select an 8-qubit chain $[97, 107, 106, 105, 117, 125, 126, 127]$ based on the lowest CZ error rate from calibration data (median CZ error $1.813 \times 10^{-3}$). All circuits use $r = 8$ qubits and $1{,}024$ shots. Counts are post-selected on Hamming-weight-$k$ outcomes and renormalized within the sector (Section~\ref{sec:architecture}); at $(8, 3)$ the sector has $56$ outcomes, well below the shot count, so the histogram-readout regime of Eq.~\ref{eq:tvd_bound} is benign here. We compare three execution layers: ideal simulator, noisy simulator (depolarizing CZ error $1.8 \times 10^{-3}$, readout bit-flip $1 \times 10^{-2}$), and QPU.

We report two distributional metrics comparing measured probability vectors $\bm{p}$ against classically computed $|\text{Pl\"ucker}|^2$ reference vectors $\bm{q}$:
\begin{equation}
\text{TVD} = \tfrac{1}{2} \textstyle\sum_i |p_i - q_i|, \quad F_{\text{cl}} = \left(\textstyle\sum_i \sqrt{p_i q_i}\right)^{\!2}.
\end{equation}
We use $F_{\text{cl}}$ (classical fidelity, also called Bhattacharyya overlap) throughout, which measures distributional similarity between probability vectors. This is distinct from quantum state fidelity obtained via tomography, which we do not perform. Both metrics are computed on the sector-renormalized probabilities defined by the post-selection of Section~\ref{sec:architecture}, so every fidelity and TVD value in this paper, the $0.973 \pm 0.004$ included, is an after-post-selection quantity; Table~\ref{tab:hardware_k} reports the accepted-shot fraction alongside each value, between $0.68$ and $0.74$ across $k$, computed from the raw counts.

\subsection{Pl\"ucker Verification}

\begin{figure}[t]
\centering
\includegraphics[width=\columnwidth]{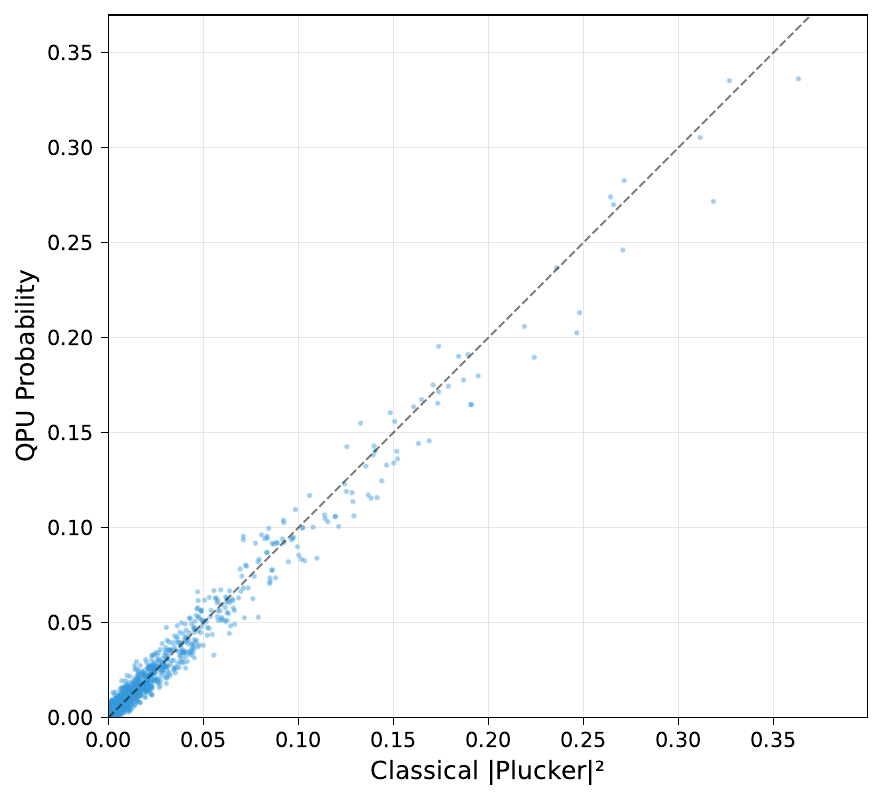}
\caption{\textbf{QPU vs.\ classical Pl\"ucker probabilities for $\Gr(3, 8)$.} Each point is one of $1{,}680$ probability components ($30$ circuits $\times$ $56$ Hamming-weight-3 outcomes). The tight clustering along the diagonal indicates faithful Grassmannian encoding on real hardware.}
\label{fig:scatter}
\end{figure}

Fig.~\ref{fig:scatter} shows the probability-by-probability comparison between QPU measurements and exact classical Pl\"ucker coordinates for $\Gr(3, 8)$. Across $1{,}680$ data points, the correlation is tight: mean TVD $= 0.088 \pm 0.011$, classical fidelity $= 0.973 \pm 0.004$.

\subsection{Near-Constant Cost in $k$}

\begin{table}[t]
\centering
\caption{IBM Kingston results across $k$ at $r = 8$. TVD and fidelity are computed on sector-renormalized probabilities; the accepted column gives the fraction of shots surviving the Hamming-weight-$k$ post-selection.}
\label{tab:hardware_k}
\begin{tabular}{@{}rccccc@{}}
\toprule
$k$ & TVD & Fidelity & Accepted & CZ gates & $\binom{8}{k}$ \\
\midrule
2 & $0.071 \pm 0.012$ & $0.984 \pm 0.006$ & $0.691$ & 24 & 28 \\
3 & $0.088 \pm 0.011$ & $0.973 \pm 0.004$ & $0.743$ & 30 & 56 \\
4 & $0.104 \pm 0.013$ & $0.963 \pm 0.005$ & $0.682$ & 32 & 70 \\
\bottomrule
\end{tabular}
\end{table}

Table~\ref{tab:hardware_k} demonstrates the central hardware result: the feature dimension grows from 28 to 70 ($2.5\times$) while TVD increases by only ${\sim}3\%$ and fidelity varies from $98.4\%$ to $96.3\%$. This is the experimental confirmation, on real quantum hardware, that increasing $k$ incurs near-constant overhead.

\begin{figure}[t]
\centering
\includegraphics[width=\columnwidth]{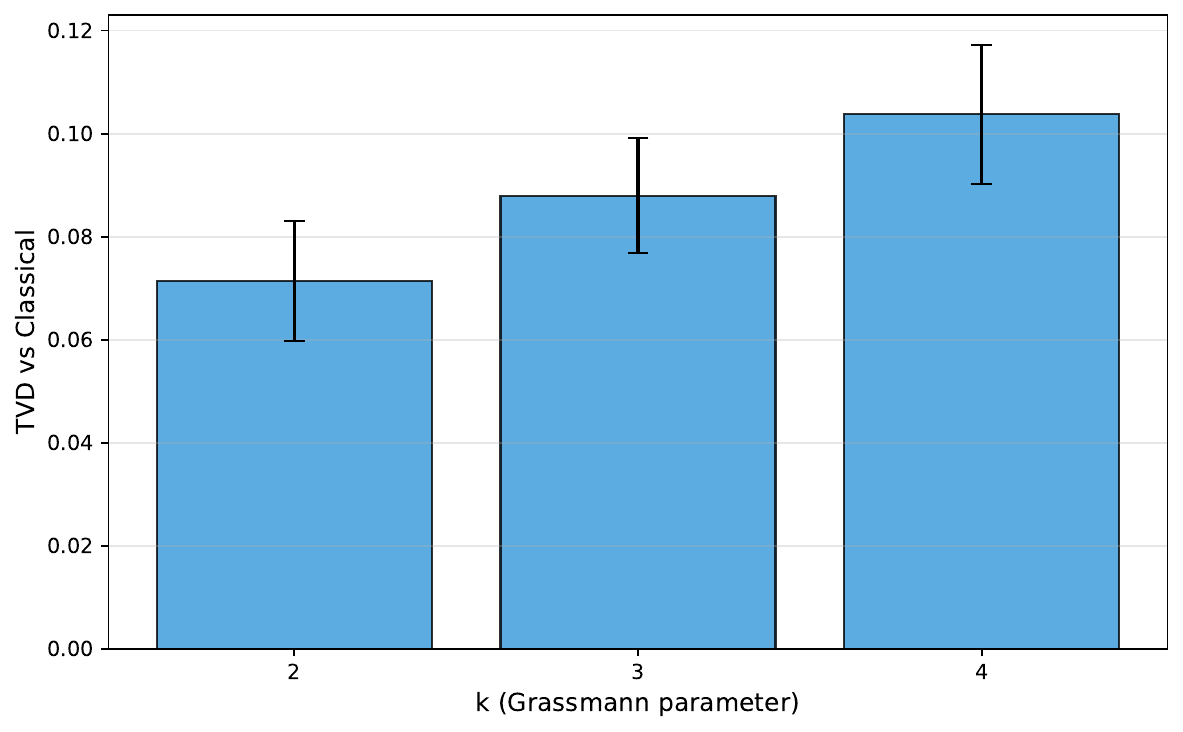}
\caption{\textbf{Hardware TVD across $k$ at $r = 8$ on IBM Kingston.} The degradation from $k = 2$ to $k = 4$ ($0.071 \to 0.104$) reflects the small increase in circuit depth (24 to 32 CZ gates), not a fundamental scaling issue. The feature dimension meanwhile grows from 28 to 56 to 70.}
\label{fig:tvd_by_k}
\end{figure}

Fig.~\ref{fig:tvd_by_k} visualizes this asymmetry directly. The TVD bars grow gently across $k$ while the underlying feature count grows combinatorially. This result is important because it rules out the possibility that hardware noise disproportionately affects higher-$k$ circuits, which would undermine the scaling argument.

\subsection{Shot Convergence}

\begin{figure}[t]
\centering
\includegraphics[width=\columnwidth]{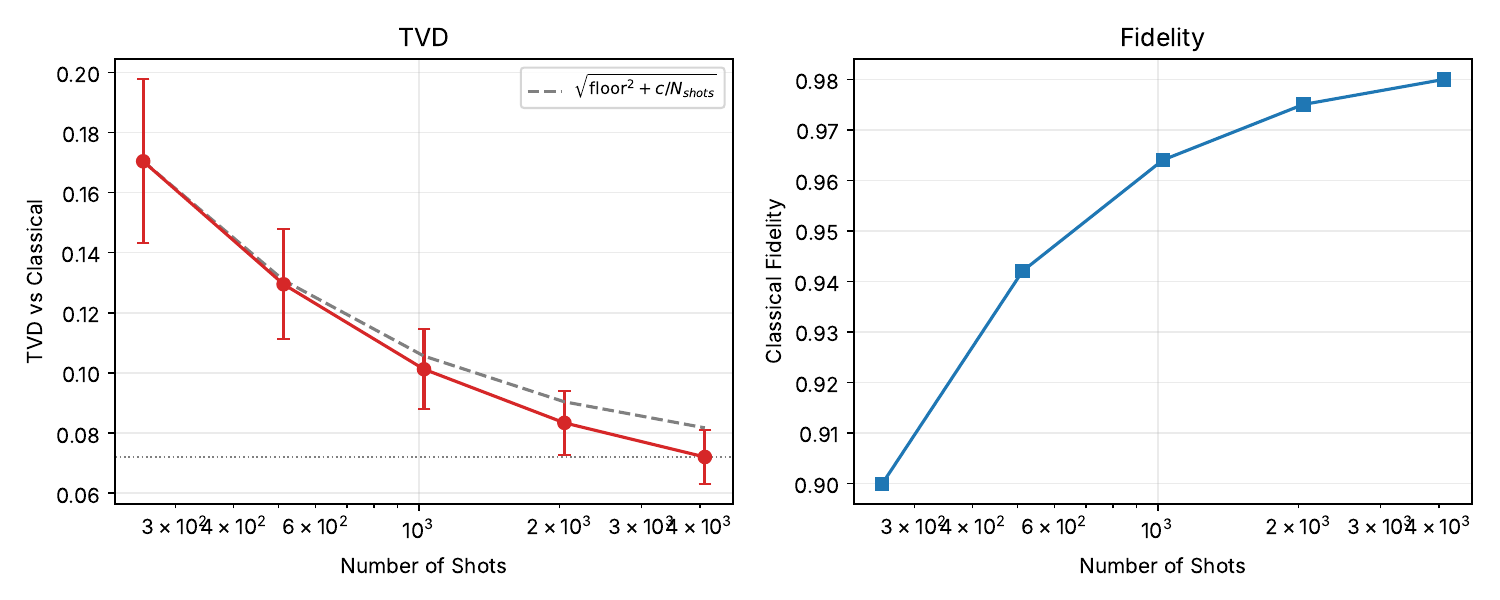}
\caption{\textbf{Shot convergence on Kingston hardware counts, $\Gr(3, 8)$.} TVD and classical fidelity at each shot level, obtained by subsampling without replacement from the recorded $4{,}096$-shot counts of 5 circuits (100 resamples per level; error bars: std over circuits and resamples). TVD falls from $0.170$ at $256$ shots to $0.072$ at $4{,}096$, where it saturates at the hardware noise floor rather than continuing the $1/\sqrt{N_\text{shots}}$ decay (dashed guide: noise floor plus shot noise in quadrature); fidelity rises from $0.90$ to $0.98$. At $1{,}024$ shots, the budget of our main experiments, TVD is ${\sim}0.10$, so shot noise and hardware noise contribute comparably there.}
\label{fig:shots}
\end{figure}

A practical consideration for any measurement-based quantum feature extraction is the number of shots required for sufficient statistical precision. Fig.~\ref{fig:shots} shows the two regimes directly on hardware data: up to ${\sim}1{,}024$ shots the TVD follows the $\BigO(1/\sqrt{N_\text{shots}})$ multinomial decay, and beyond that it saturates at the $0.072$ hardware noise floor, consistent with the $k{=}3$ row of Table~\ref{tab:hardware_k}. Additional shots cannot buy precision past that floor; at $1{,}024$ shots, sampling fidelity is $0.96$, already within two points of the saturation value.

\section{The Grassmann Sign Problem and Its Resolution}
\label{sec:sign_problem}

The results in the preceding sections establish that the quantum circuit correctly encodes Grassmannian geometry and that increasing $k$ is nearly free on hardware. However, when we attempt to use these quantum features for the classification tasks from Section~\ref{sec:exp1}, a fundamental obstacle emerges that we believe is of independent interest to the quantum machine learning community.

\subsection{The Problem}

Computational-basis measurement yields probabilities $|c_S|^2 = |\phi_S(V)|^2$, the \emph{squared} Pl\"ucker coordinates. Section~\ref{sec:orientation} showed why this loses exactly the orientation: the states encoding $V$ and $-V$ share a density matrix. Proposition~\ref{prop:separation}(iii) turns the observation into a statement about learning: any classifier on Born-rule probabilities of isolated encodings has expected accuracy exactly $1/2$ on the 3-body determinant task, on ideal hardware as on noisy hardware.

The experiment confirms the prediction. A classifier trained on QPU-extracted $|\text{Pl\"ucker}|^2$ features achieves $53.3\%$ accuracy on IBM Kingston, matching the simulator value ($53.2\%$); both read as chance, as part (iii) of Proposition~\ref{prop:separation} requires. The limitation is measurement-theoretic, and noise plays no role in it.

\subsection{Variational Layers Cannot Recover Signs}

A natural hope is that trainable variational layers could learn to encode sign information into the probability distribution. Theory already rules this out: a global phase commutes with every unitary, so for any appended circuit, trainable or not, the outputs for $V$ and $-V$ still share a density matrix, and Proposition~\ref{prop:separation}(ii) applies to the measured probabilities unchanged. We sweep variational depth $D \in \{0, 1, 2, 3\}$ with both amplitude readout (simulator only) and probability readout (hardware compatible) to illustrate this fact and to check the amplitude side.

\begin{figure}[t]
\centering
\includegraphics[width=\columnwidth]{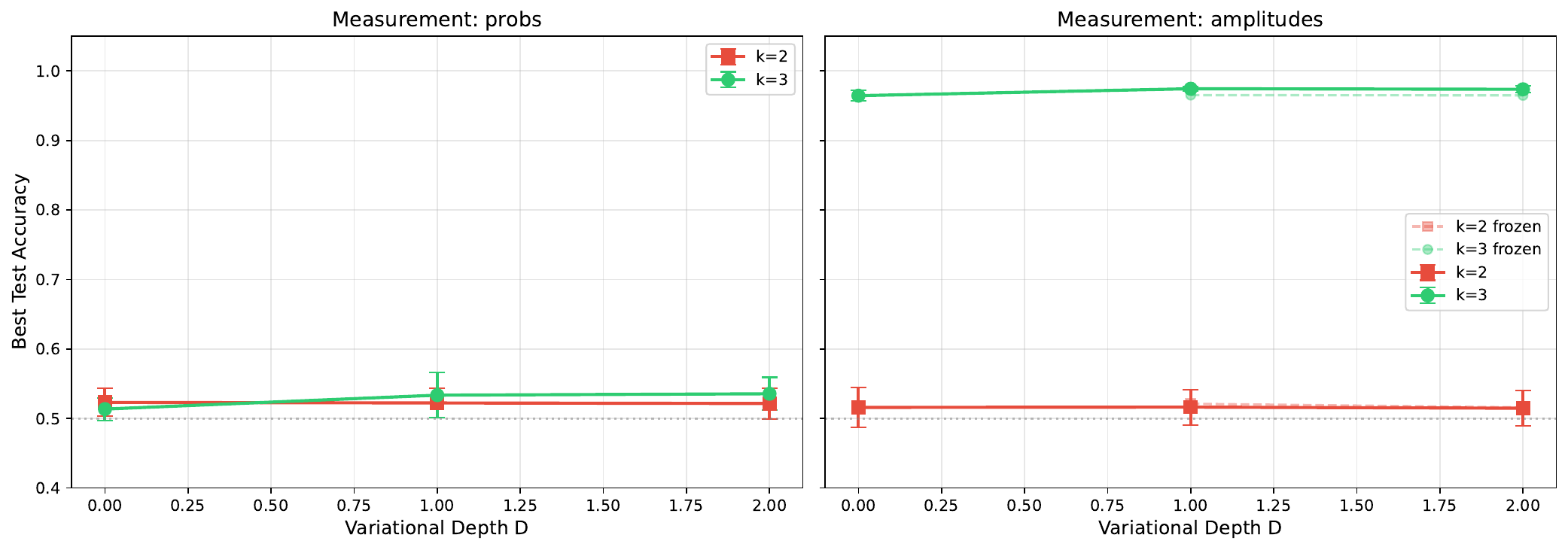}
\caption{\textbf{Variational depth sweep on the 3-body task ($r = 8$).} Left: with probability readout (hardware compatible), all depths and both $k$ values remain at chance (${\sim}53\%$). Right: with amplitude readout (simulator only), $k{=}3$ achieves ${\sim}97\%$ at all depths, confirming the information is present. The encodings of $V$ and $-V$ share a density matrix already before any measurement, so no readout of the isolated register separates them at any depth (Proposition~\ref{prop:separation}); a coherent reference in the preparation is what makes the sign observable, as the Hadamard test and the vacuum reference below do.}
\label{fig:variational}
\end{figure}

Fig.~\ref{fig:variational} shows the result unambiguously: variational layers do not help. With probability readout, accuracy remains at chance regardless of depth. With amplitude readout, $k = 3$ achieves ${\sim}97\%$ even at $D = 0$, confirming that the Grassmannian feature encoding itself is correct and that the information exists in the quantum state.

\subsection{Resolution via the Hadamard Test}

The sign problem has a theoretically exact resolution that emerges from the geometric structure of the task itself. By the Cauchy-Binet formula, $\mathrm{sign}(\det(MV))$ equals the sign of $\braket{\psi_M | \psi_V}$, the inner product between the Grassmann state of the data ($\ket{\psi_V}$) and the Grassmann state of the task matrix ($\ket{\psi_M}$, prepared from $M^\top$ using the same Givens circuit). This is precisely the relative phase that Section~\ref{sec:orientation} identified as observable. The Hadamard test extracts it using an ancilla qubit: the probability of measuring $\ket{0}$ on the ancilla is $P(0) = \frac{1}{2}(1 + \mathrm{Re}\braket{\psi_M|\psi_V})$.

Three bookkeeping points make the protocol well defined. First, the reference. The matrix $M$ defines the task and is known to the experimenter, so $\ket{\psi_M}$ is compiled into the circuit under the positive-diagonal QR convention of Eq.~\ref{eq:phi}; that convention is what fixes the phase the test reads, and both preparations must share it. The learned-head experiments of Section~\ref{sec:exp1} and of the preceding subsections involve no such knowledge: there the classifier only sees labeled examples. Second, control. The test requires the controlled version of the preparation unitaries, and this is where the depth overhead originates. Third, margin. Estimating the sign of an overlap of magnitude $s$ from independent shots requires a budget of order $1/s^2$ at fixed confidence, so samples near the decision boundary dominate the cost, and accuracy as a function of $|s|$ is more informative than a single average. For isotropic inputs the typical margin is $1/\sqrt{D}$ by Eq.~\ref{eq:margin_moment}, so this budget itself grows with the dimension.

\begin{figure}[t]
\centering
\includegraphics[width=\columnwidth]{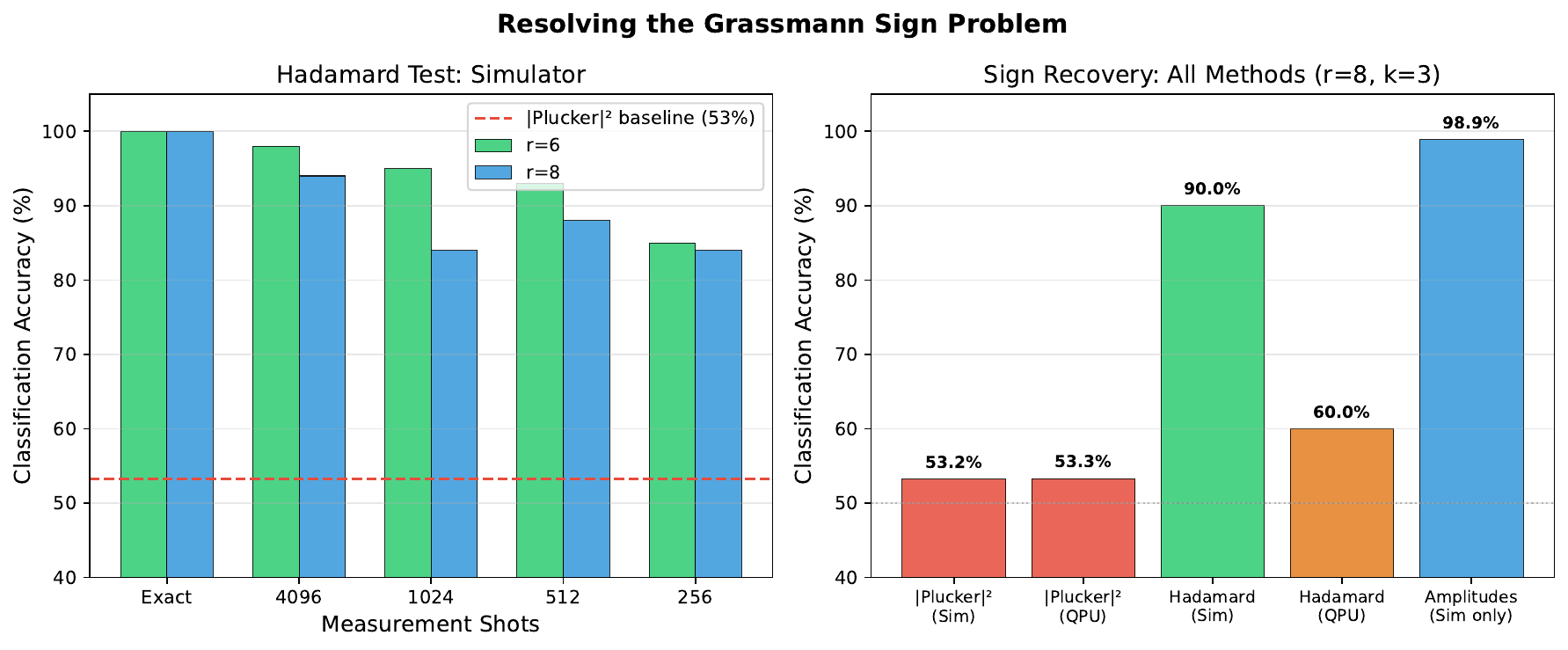}
\caption{\textbf{Hadamard test resolution of the sign problem ($r{=}8$, $k{=}3$).} Left: simulator accuracy vs.\ shots for $r \in \{6, 8\}$. Right: all readout methods compared. The progression from $|\text{Pl\"ucker}|^2$ (53\%) through QPU Hadamard test (60\%) and simulator (90\%) to full amplitudes (99\%) traces a path from current to future hardware capability.}
\label{fig:hadamard}
\end{figure}

Fig.~\ref{fig:hadamard} demonstrates that the Hadamard test completely resolves the sign problem in simulation: $100\%$ accuracy at the statevector level, $90\%$ at $4{,}096$ shots for $r = 8$. On IBM Kingston, the test achieves $60\%$, which is above the $|\text{Pl\"ucker}|^2$ baseline ($53.3\%$) but limited by circuit depth. The controlled-\texttt{SingleExcitation} gates required by the Hadamard test decompose into ${\sim}1{,}750$ native gates (${\sim}60\times$ the standard circuit), exceeding the noise tolerance of current hardware. This identifies a concrete hardware target: CZ error rates approximately $10\times$ lower (${\sim}2 \times 10^{-4}$) would bring the Hadamard test within the high-fidelity regime.

\begin{figure}[t]
\centering
\includegraphics[width=\columnwidth]{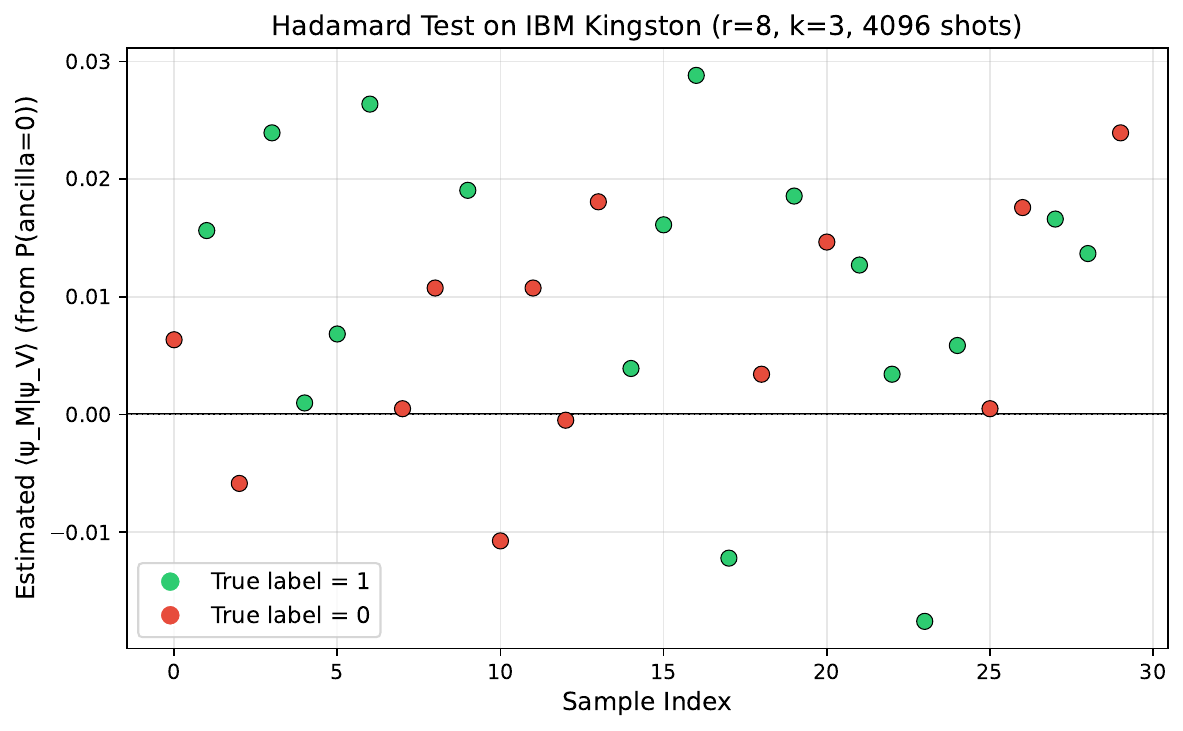}
\caption{\textbf{Hadamard test on IBM Kingston ($r{=}8$, $k{=}3$, $4{,}096$ shots).} Each point is one sample, colored by true label. The estimated overlap $\braket{\psi_M|\psi_V}$ shows partial separation, yielding $60\%$ accuracy. Many points cluster near zero regardless of label, reflecting the deep circuit's low fidelity (${\sim}5\%$ estimated from $1{,}750$ CZ gates at $1.8 \times 10^{-3}$ error rate).}
\label{fig:hadamard_hw}
\end{figure}

Fig.~\ref{fig:hadamard_hw} shows the raw Hadamard test data from Kingston. Despite the challenging circuit depth, the estimated overlaps show a visible, though noisy, separation between positive and negative labels. The fact that any signal survives $1{,}750$ CZ gates at $1.8 \times 10^{-3}$ error rate is itself notable, suggesting that the signal structure of the Grassmannian inner product is partially robust to depolarizing noise.

\subsection{A Shallower Interference Readout: the Vacuum Reference}
\label{sec:vacuum}

The depth bottleneck of the Hadamard test originates in controlling the entire preparation unitary. The structure of the Givens circuit admits a shorter route to the same overlap. Let $F = 1^k 0^{r-k}$, let $U_V$ and $U_T$ denote the uncontrolled Givens preparations of data and reference, and let $G = U_T^\dagger U_V$. Ideal particle-conserving rotations leave the vacuum invariant, so $G\ket{0^r} = \ket{0^r}$. Prepare the superposition $(\ket{0^r} + \ket{F})/\sqrt{2}$, for instance with one Hadamard and a CNOT ladder on the occupied block, apply $G$ once, and estimate the coherence between $\ket{0^r}$ and $\ket{F}$: since $G$ conserves particle number, $\braket{0^r|G|F} = 0$, and the observable
\begin{equation}
O = \ket{0^r}\!\bra{F} + \ket{F}\!\bra{0^r}
\label{eq:vacuum_obs}
\end{equation}
has expectation value $\braket{O} = \mathrm{Re}\braket{F|G|F} = \mathrm{Re}\braket{\psi_T|\psi_V}$. The physically read phase is relative to the vacuum branch, which replaces the ancilla of the Hadamard test. No controlled-\texttt{SingleExcitation} gates appear: $G$ costs two uncontrolled cascades, $\BigO(k^2 r)$ gates in place of the ${\sim}60\times$ overhead measured above.

The closest precedent is the matchgate-shadow protocol of Wan \etal~\cite{wan2023matchgate}, which also prepares a superposition with the vacuum and reads a vacuum--Slater coherence to estimate overlaps of fermionic Gaussian states. Our contribution is the specialization of this access to Grassmannian orientation: the task-level use with a compiled reference, the single-Pauli readout $X_1 X_2 X_3$ for $k = 3$ with its even-$k$ caveat, and the margin-resolved benchmark against the Hadamard test below.

For $k = 3$, and in the absence of leakage out of the $\{0, k\}$-weight subspace, the observable reduces to the Pauli product $X_1 X_2 X_3$ on the occupied block: flipping three bits changes the parity of the Hamming weight, so every matrix element of $X_1 X_2 X_3$ internal to the weight-3 sector vanishes, and only the vacuum coherence survives. For even $k$ a spurious intra-sector contribution can survive, and the selective observable of Eq.~\ref{eq:vacuum_obs} or a verified decoding circuit is required. We verified both statements numerically: on random frames at $\Gr(3,6)$ and $\Gr(3,8)$ the circuit overlap agrees with $\det(Q_T^\top Q_V)$ to $10^{-16}$ through both the selective observable and $X_1 X_2 X_3$, mirrored pairs $(V, -V)$ return overlaps of opposite sign, and at $k = 4$ the Pauli product deviates by up to $0.18$ while the selective observable stays exact.

\begin{figure}[t]
\centering
\includegraphics[width=\columnwidth]{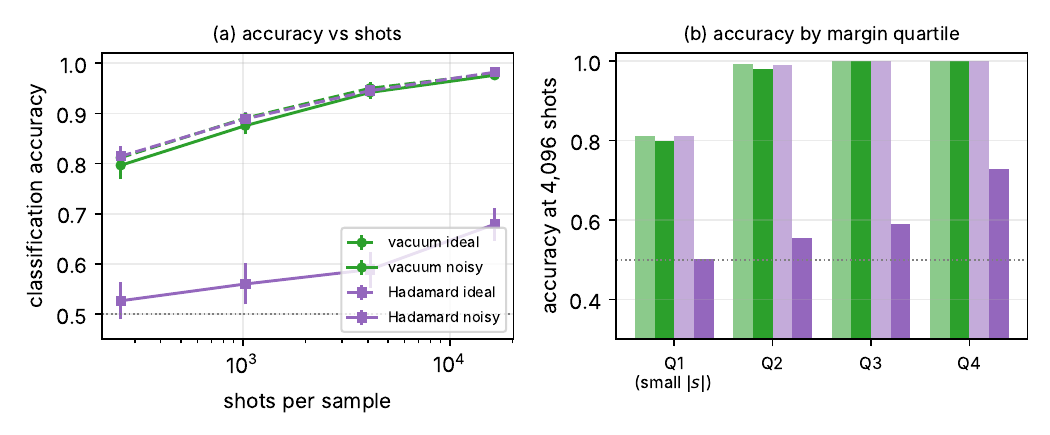}
\caption{\textbf{Paired comparison of the two interference readouts in simulation ($r{=}8$, $k{=}3$, 100 mirrored pairs).} (a) Classification accuracy against shots per sample (mean $\pm$ std over 20 shot-noise repetitions). Dashed: ideal; solid: with the noise parameters of Section~\ref{sec:exp3}, applied gate by gate to the 38 two-qubit gates of the vacuum circuit and as an aggregate depolarizing channel at the ${\sim}1{,}750$-gate depth of the controlled cascade. The noisy Hadamard curve is consistent with the $60\%$ measured on hardware, a check limited by the small hardware sample. (b) Accuracy at $4{,}096$ shots by quartile of the margin $|s|$: errors concentrate where the margin is small, consistent with the $1/s^2$ shot budget.}
\label{fig:vacuum_vs_hadamard}
\end{figure}

In simulation, the paired protocol behaves as designed (Fig.~\ref{fig:vacuum_vs_hadamard}). We compare the two readouts on a common test set of 100 mirrored pairs $(V, -V)$ at $r = 8$, with the noise parameters of Section~\ref{sec:exp3}: per-gate two-qubit depolarizing on the 38 two-qubit gates of the vacuum circuit, evolved exactly at the density-matrix level, and an aggregate depolarizing channel at the measured ${\sim}1{,}750$-gate depth for the Hadamard test, whose per-gate decomposition we do not simulate. In the ideal case the two readouts coincide, as they must, since both estimate the same overlap with comparable per-shot variance ($94$--$95\%$ at $4{,}096$ shots, limited by shot noise on small margins alone). Under noise the vacuum circuit retains an effective signal fraction of $0.89$, against $0.04$ for the Hadamard test, and at $4{,}096$ shots classifies at $94.2\%$ against $58.9\%$. We report two uncertainties for each number, since they answer different questions: variability over shot-noise repetitions on the fixed test set ($\pm 1.3\%$ and $\pm 3.6\%$), and a bootstrap over the 100 input pairs ($\pm 1.1\%$ and $\pm 1.2\%$). The simulated $58.9\%$ is consistent with the $60\%$ measured on Kingston above; with about 30 hardware examples this is a weak check of the aggregate model rather than a validation, and the paired hardware run is the real test. The gate counts quoted here are logical counts (SE rotations and prep CNOTs); native CZ counts after transpilation and two-qubit depth will be reported with the hardware runs. The same gap appears in the mirror-consistency diagnostic, the fraction of pairs whose two predictions are opposite as they should be: $92\%$ against $54\%$ at $4{,}096$ shots. The residual errors of the vacuum readout concentrate in the smallest-margin quartile, as the $1/s^2$ budget argument predicts. The hardware half of the paired comparison remains to be run, and if we run a single new IBM experiment it is this one, with results resolved by margin.

\section{Discussion}
\label{sec:discussion}

\subsection{Scope of Results}

At matched task output this work claims no computational advantage. For the orientation score itself the classical cost is small: given the bases, $\det(Q_T^\top Q_V)$ costs $\BigO(rk^2 + k^3)$ by Cauchy-Binet, so the supervised task never needs the $D$-dimensional feature list on either side. What the enumeration benchmarks of Appendix~\ref{app:enum} measure is the cost of producing the generic feature list, which grows combinatorially. What the hardware experiments establish is correctness: the Givens circuit produces the right features, and increasing $k$ incurs minimal overhead. At $r = 8$, classical Pl\"ucker computation takes microseconds, and there is no scenario in which running the same calculation on a quantum computer would be faster today.

Because the headline results differ in who knows the task reference and in where learning happens, Table~\ref{tab:access_model} states the access model of each. In particular, the Hadamard test results use the known reference $M$ compiled into the circuit and involve no learning, while the classification results learn a head from labeled examples without access to $M$.

\begin{table}[t]
\centering
\caption{Access model for each headline result.}
\label{tab:access_model}
\footnotesize
\begin{tabular}{@{}p{2.45cm}p{1.75cm}p{1.6cm}p{1.6cm}@{}}
\toprule
Result & Reference $M$ & Training & Inference \\
\midrule
Synthetic tasks (Table~\ref{tab:anello1}, Fig.~\ref{fig:multi_task}) & Generator only (labels) & Classical head, train split & Exact classical features \\
\addlinespace
Pl\"ucker verification (Table~\ref{tab:hardware_k}) & None (no task) & None & QPU histogram \\
\addlinespace
QPU $|\text{Pl\"ucker}|^2$ classification & Generator only & Classical head on QPU features & QPU features, classical head \\
\addlinespace
Variational sweep (Fig.~\ref{fig:variational}) & Generator only & Head and layers, simulator & Simulator \\
\addlinespace
Hadamard test (Figs.~\ref{fig:hadamard}--\ref{fig:hadamard_hw}) & Known, compiled into circuit & None & QPU, per-sample interference \\
\bottomrule
\end{tabular}
\end{table}

Our synthetic tasks are designed to isolate representational capacity, not to model natural data. The block-diagonal pattern in the multi-task heatmap (Fig.~\ref{fig:multi_task}) is clean precisely because the tasks are constructed to require a specific Grassmannian order. On real-world data, the boundaries between $k$-body orders would be blurred, and the practical benefit of $k > 2$ would depend on how much irreducible higher-order structure the data contains. The sequence task (Section~\ref{sec:exp1}, Fig.~\ref{fig:sequence_main}) offers a first step toward this question, showing that a sliding window Gr(3,r) model extracts signal that no other baseline captures, but the 54\% accuracy also shows that token selection remains an open challenge.

\subsection{Practical Outlook}

Two conditions govern the hardware feasibility of the protocols studied here: noise low enough for faithful circuit execution, and, for sign-dependent tasks, depth support for interference readout. For the standard Pl\"ucker circuit at $r = 32$, the first requires CZ errors of approximately $10^{-4}$. For the Hadamard test, whose controlled gates expand the circuit by ${\sim}60\times$, the second requires either CZ errors of approximately $2 \times 10^{-4}$ at small $r$ (as estimated in Section~\ref{sec:sign_problem}) or ${\sim}10^{-5}$ at larger $r$, unless circuit optimization techniques substantially reduce the depth overhead. The vacuum-reference readout of Section~\ref{sec:vacuum} removes the controlled gates entirely and brings the second condition close to the first: in the simulated paired comparison it retains an effective signal fraction of $0.89$ at the noise level where the Hadamard test retains $0.04$, and the corresponding hardware runs are the direct next step. Error-corrected hardware would satisfy both conditions.

The connection to quantum chemistry~\cite{peruzzo2014vqe, kandala2017hardware} is worth emphasizing: Slater determinant preparation via Givens rotations is a mature technique with decades of algorithmic development. Circuit optimization, error mitigation, and compilation strategies developed for molecular simulation can be directly transferred to our setting, potentially reducing the depth overhead for the Hadamard test.

\subsection{Reproducibility}

An artifact accompanying the paper contains, for every reported number, the script that regenerates it from seed to figure, the fixed tuning budgets and data splits, the software environment, the compiled circuits and qubit layouts for the hardware runs, and the raw count data from IBM Kingston. All circuits and classification heads used in the reported experiments are fully specified in Section~\ref{sec:architecture}.

\section{Related Work}
\label{sec:related}

\textbf{Quantum feature maps.} The idea of using quantum circuits to compute feature representations for classical data has been explored extensively in the quantum kernel literature~\cite{havlicek2019supervised, schuld2020circuit}. Dequantization results~\cite{tang2019recommendation} have shown that some claimed quantum ML advantages can be matched classically, underscoring the need for rigorous advantage arguments. Our approach differs from generic quantum feature maps in that the structure at stake is the specific combinatorial geometry of Grassmannian features rather than the expressivity of an arbitrary quantum circuit.

\textbf{Subspace states and determinant kernels.} Kerenidis and Prakash~\cite{kerenidis2022subspace} constructed quantum states with minors as amplitudes and studied determinant sampling from them; our encoding circuit realizes the same family of states via Givens cascades. Wolf and Shashua~\cite{wolf2003kernel} established the identity between the inner product of two vectors of minors and the determinant $\det(Q_A^\top Q_B)$, together with the dependence of its sign on the choice of oriented basis. These works delimit our contribution, which concerns measurement: which part of the encoded geometry survives Born-rule readout, at what cost each access level comes, and how both behave on current hardware.

\textbf{Efficient attention alternatives.} Linear attention~\cite{katharopoulos2020linear}, state-space models~\cite{gu2022efficiently}, and Zhang's Grassmann flows~\cite{zhang2025grassmann} reduce the quadratic cost of self-attention. We extend the geometric approach to $k > 2$ via quantum computation.

\textbf{Variational quantum algorithms.} The broader framework of variational quantum algorithms~\cite{cerezo2021variational, bharti2022noisy} provides the computational paradigm within which our architecture operates. The Givens rotation circuit for Slater determinant preparation is standard in quantum chemistry~\cite{peruzzo2014vqe, kandala2017hardware, arute2020hartree}. We apply it to a novel domain (sequence modeling) and identify the sign problem as a new challenge specific to the ML setting. The barren plateau phenomenon~\cite{mcclean2018barren} is a known concern for variational circuits; our particle-conserving ansatz restricts the optimization landscape to the $k$-particle sector, which may offer partial mitigation, though a formal analysis is left to future work.

\textbf{Geometric deep learning.} Manifold-valued representations appear in hyperbolic networks~\cite{ganea2018hyperbolic} and equivariant architectures~\cite{cohen2016group}. Our work identifies a specific geometric setting where the manifold structure is quantum-native.

\section{Conclusion}
\label{sec:conclusion}

Two ordered triples with opposite orientations define the same physical state in isolation, and this single fact organizes everything we measured. On the impossibility side, a symmetry argument shows that classifiers on inversion-even features, pairwise Pl\"ucker coordinates and Born-rule probabilities alike, sit at exact chance on orientation tasks, and no appended circuit changes this; experiment confirms it on simulator and on IBM Kingston. On the cost side, which classical output is requested decides everything: the circuit reproduces the correct distributions on hardware with near-constant overhead in $k$, but reconstructing the full histogram at scale is excluded by a coverage bound ($\mathrm{TVD} \geq 0.78$ at $1{,}024$ shots on $\Gr(5,32)$, $0.94$ observed). For the narrower task of reading orientation, interference against a phase-fixed reference suffices: the Hadamard test reaches $90$--$100\%$ in simulation and $60\%$ on hardware, limited by the depth of controlled preparation, and the vacuum-reference protocol of Section~\ref{sec:vacuum} removes that depth, classifying at $94.2\%$ against $58.9\%$ in noisy simulation at matched inputs. Its hardware run is the designated next experiment. The accounting tables of Sections~\ref{sec:architecture} and \ref{sec:exp2} state what each access level delivers and costs, so that what the paper documents, the combinatorial growth of enumerating the generic feature list and the measured cost of each readout, stays cleanly separated from what it does not claim, a computational advantage at matched task output.

\appendix
\section{Enumeration Benchmarks}
\label{app:enum}

This appendix collects the enumeration benchmarks referenced in Section~\ref{sec:exp2}. On provenance: classical timings up to the memory limit are measured (beyond it, points are omitted rather than extrapolated), quantum CZ counts are computed from the circuit construction, and quantum wall-clock times are estimates built from the stated gate-time and scheduling assumptions. All curves compare enumeration against state preparation at matched features; task-level conclusions go through the readout accounting of Section~\ref{sec:readout} and Table~\ref{tab:matched_output}.

\begin{figure}[t]
\centering
\includegraphics[width=\columnwidth]{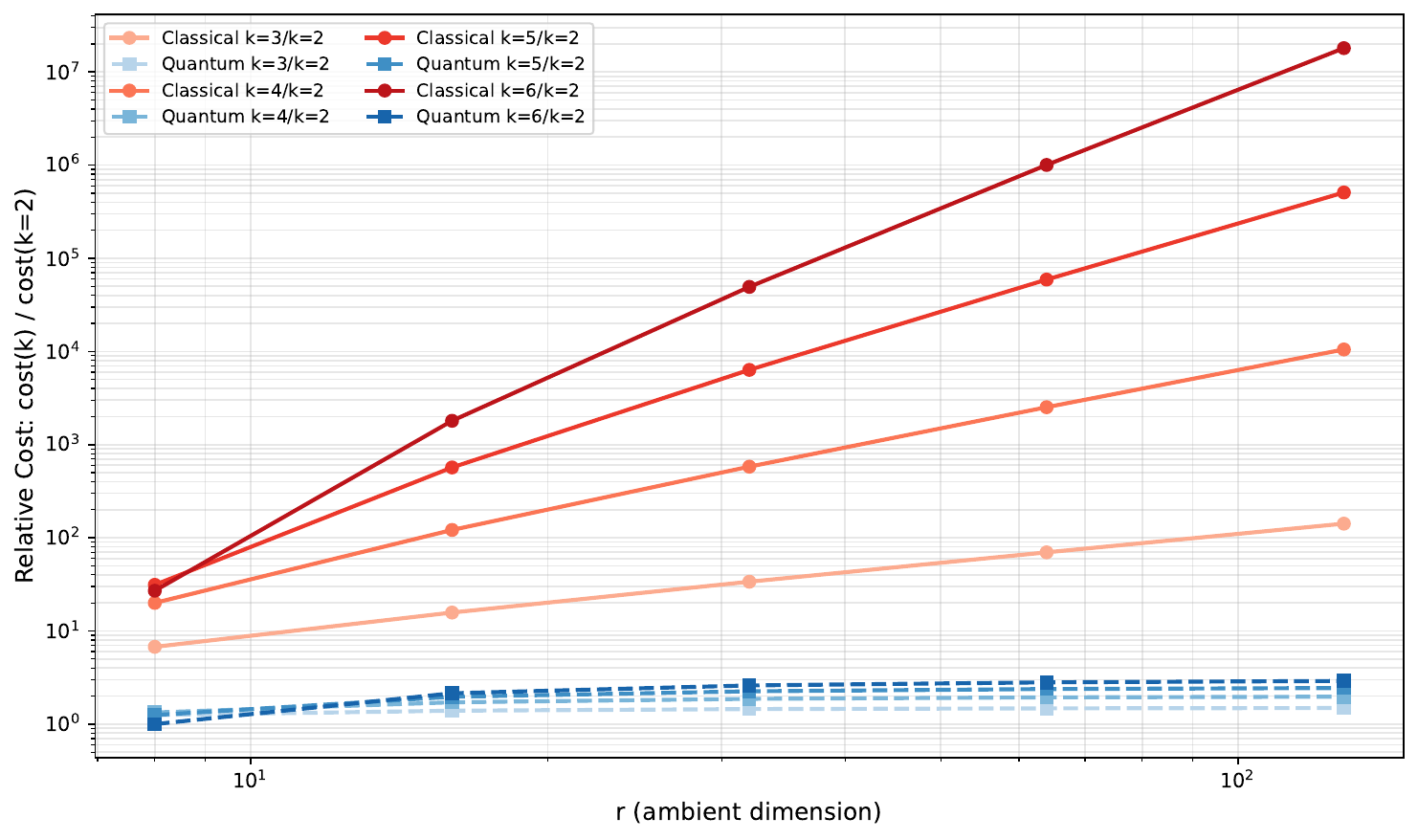}
\caption{\textbf{Relative cost of increasing $k$, normalized to $k{=}2$.} Classical relative cost (red) reaches $>10^7\!\times$ at $r = 128$, $k = 6$; quantum relative cost (blue) stays below $3\times$ throughout. This unit-free comparison isolates the cost of the architectural choice to increase $k$, independent of absolute execution speed.}
\label{fig:relative_scaling}
\end{figure}

\begin{figure}[t]
\centering
\includegraphics[width=\columnwidth]{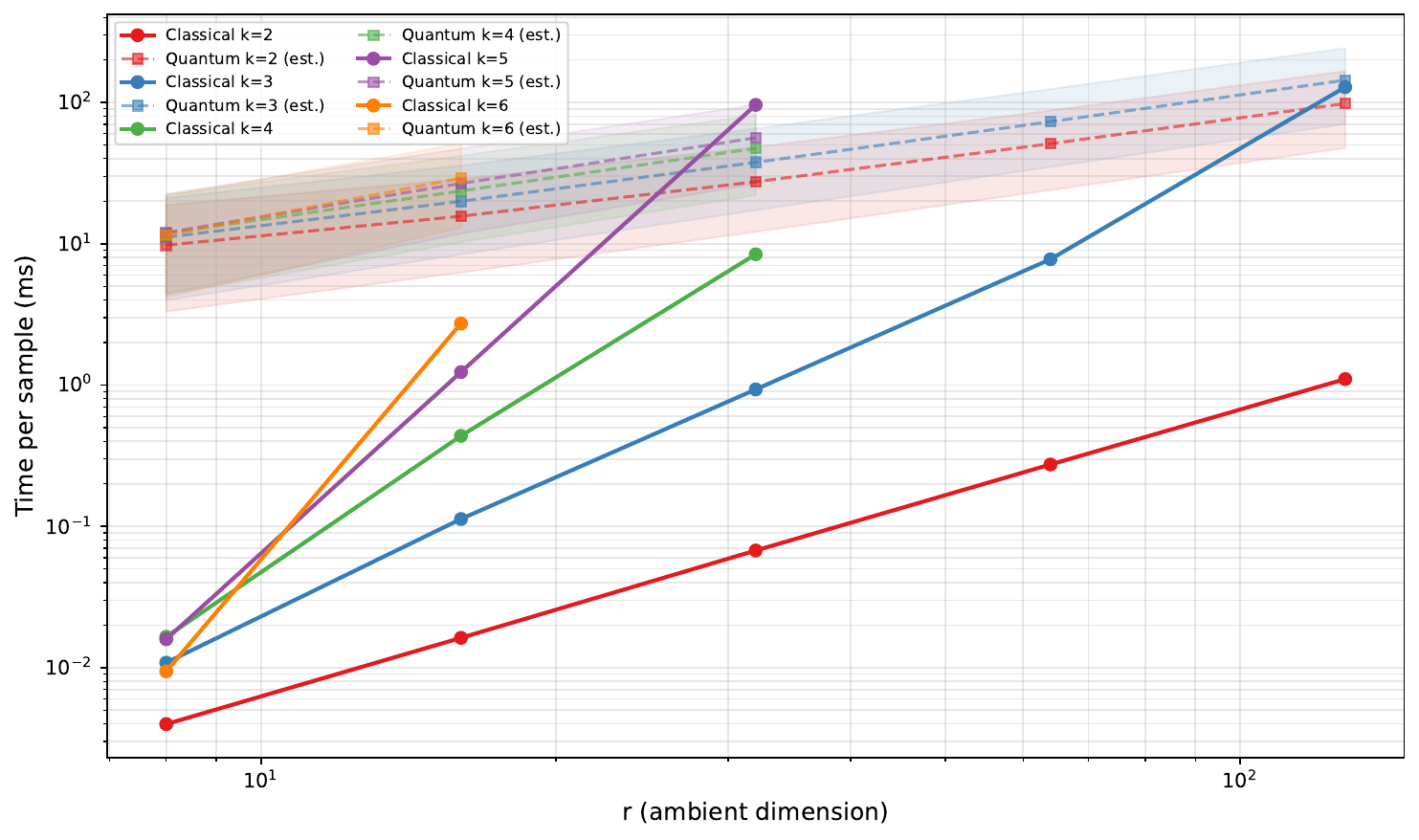}
\caption{\textbf{Classical vs.\ estimated quantum wall-clock time.} Classical computation (solid lines) is faster at all tested scales. Shaded regions show pessimistic-to-optimistic quantum estimates including shot overhead, gate times, and scheduling.}
\label{fig:wallclock}
\end{figure}

Fig.~\ref{fig:relative_scaling} shows the relative cost of increasing $k$, normalized to $k = 2$, for both sides. Fig.~\ref{fig:wallclock} shows the absolute comparison with estimated quantum wall-clock time, including shot overhead ($1{,}024$ shots), gate time ($80$~ns), and scheduling overhead ($3\times$); classical computation is faster at all tested scales.

\end{document}